\documentclass{aa}  

\usepackage{graphicx}
\usepackage{txfonts}
\usepackage{lipsum}
\usepackage{subcaption}         
\usepackage{lscape}             
\usepackage{placeins}           
                                
\usepackage{natbib}
\usepackage{amsmath} 
\usepackage{amssymb}
\usepackage{mathtools}
\usepackage{microtype}
\usepackage[dvipsnames]{xcolor}
\definecolor{CiteRed}{RGB}{110, 0, 0}
\usepackage{multirow}
\usepackage{array}
\usepackage{makecell}
\usepackage{siunitx}
\usepackage{gensymb}
\usepackage{booktabs}
\usepackage{graphicx}
\usepackage{subcaption}
\usepackage{verbatim}
\usepackage{orcidlink}
\graphicspath{{fig/}}

\newcommand{\mj}{MJ1206}
\newcommand{\gravity}{\textsc{Gravity.jl}}
\newcommand{\drms}{\Delta_{\mathrm{rms}}}
\newcommand{\chipl}{\chi^2_{\mathrm{pl}}}
\newcommand{\chiext}{\chi^2_{\mathrm{ext}}}
\newcommand{\Npix}{N_{\mathrm{pix}}}
\newcommand{\vect}[1]{\boldsymbol{#1}}
\newcommand{\mat}[1]{\mathsf{#1}}
\newcommand{\figph}[3]{%
  \IfFileExists{#1}{\includegraphics[width=#2]{#1}}{%
  \fbox{\begin{minipage}[c][#3][c]{\dimexpr#2-2\fboxsep-2\fboxrule\relax}\centering\small\textcolor{red}{Figure placeholder\\\texttt{\detokenize{#1}}}\end{minipage}}}}

\usepackage{hyperref}
\hypersetup{
    bookmarks,
    breaklinks,
    colorlinks,
    citecolor=CiteRed,  
    linkcolor=NavyBlue, 
    urlcolor=NavyBlue,  
    linktoc=page,
    pdftitle={A JWST-updated strong-lensing model of MACS~J1206.2$-$0847: extended surface-brightness constraints from the Snake arc},
    pdfkeywords={Galaxies: clusters: general; Gravitational lensing: strong; Cosmology: observations},
    pdfauthor={Lorenzo Bazzanini},
    pdfcreator={\LaTeX}
}

\begin{document}

\title{
A JWST-updated strong-lensing model of MACS~J1206.2$-$0847: extended surface-brightness constraints from the Snake arc}
\titlerunning{Snake arc extended SB modelling in MJ1206 with JWST}

\author{
L.~Bazzanini\corrauth{lorenzo.bazzanini[at]inaf[dot]it}\inst{\ref{aff1},\ref{aff24},\ref{aff12}}\orcidlink{0000-0003-0727-0137}
\and M.~Lombardi\inst{\ref{aff4}}\orcidlink{0000-0002-3336-4965}
\and G.~Di~Rosa\inst{\ref{aff1},\ref{aff2},\ref{aff12}}\orcidlink{0009-0001-9416-0923}
\and P.~Rosati\inst{\ref{aff1},\ref{aff2},\ref{aff12}}\orcidlink{0000-0002-6813-0632}
\and G.~Angora\inst{\ref{aff3},\ref{aff1}}\orcidlink{0000-0002-0316-6562}
\and P.~Bergamini\inst{\ref{aff2}}\orcidlink{0000-0003-1383-9414}
\and G.~Granata\inst{\ref{aff9}}\orcidlink{0000-0002-9512-3788}
\and C.~Grillo\inst{\ref{aff4},\ref{aff7}}\orcidlink{0000-0002-5926-7143}
\and M.~Meneghetti\inst{\ref{aff2},\ref{aff5}}\orcidlink{0000-0003-1225-7084}
\and A.~Acebron\inst{\ref{aff6},\ref{aff7}}\orcidlink{0000-0003-3108-9039}
\and N.~Bianchetti\inst{\ref{aff4}}\orcidlink{0009-0000-5309-3341}
\and M.~D'Addona\inst{\ref{aff3}}\orcidlink{0000-0003-3445-0483}
\and W.~J.~R.~Enzi\inst{\ref{aff24}}\orcidlink{0009-0004-2992-3148}
\and M.~Fogliardi\inst{\ref{aff1},\ref{aff2},\ref{aff12}}\orcidlink{0009-0006-4964-5311}
\and A.~Mercurio\inst{\ref{aff3},\ref{aff8},\ref{aff10}}\orcidlink{0000-0001-9261-7849}
\and S.~Schuldt\inst{\ref{aff15},\ref{aff16},\ref{aff7}}\orcidlink{0000-0003-2497-6334}
\and C.~Spingola\inst{\ref{aff24}}\orcidlink{0000-0002-2231-6861}
\and E.~Vanzella\inst{\ref{aff2}}\orcidlink{0000-0002-5057-135X}
}

\authorrunning{L.~Bazzanini et al.}

\institute{Dipartimento di Fisica e Scienze della Terra, Universit\`a degli Studi di Ferrara, Via Giuseppe Saragat 1, 44122 Ferrara, Italy\label{aff1}
\and
INAF-IRA -- Istituto di Radioastronomia, via Gobetti 101, I-40129, Bologna, Italy\label{aff24}
\and
INFN -- Sezione di Ferrara, via Saragat 1, I--44122, Ferrara, Italy\label{aff12}
\and
Dipartimento di Fisica "Aldo Pontremoli", Universit\`a degli Studi di Milano, Via Celoria 16, 20133 Milano, Italy\label{aff4}
\and
INAF-OAS -- Osservatorio di Astrofisica e Scienza dello Spazio di Bologna, Via Piero Gobetti 93/3, 40129 Bologna, Italy\label{aff2}
\and
INAF-IASF, Via Alfonso Corti 12, 20133 Milano, Italy\label{aff7}
\and
Instituto de F\'isica de Cantabria (CSIC-UC). Avda. Los Castros s/n. 39005 Santander, Spain\label{aff6}
\and
INAF-OACN -- Osservatorio Astronomico di Capodimonte, Via Moiariello 16, 80131 Napoli, Italy\label{aff3}
\and
Institute of Cosmology and Gravitation, University of Portsmouth, Burnaby Road, Portsmouth PO1 3FX, UK\label{aff9}
\and
Finnish Centre for Astronomy with ESO (FINCA), University of Turku, FI-20014 Turku, Finland\label{aff15}
\and
Department of Physics, P.O. Box 64, University of Helsinki, FI-00014 Helsinki, Finland\label{aff16}
\and
INFN -- Sezione di Bologna, Viale Berti Pichat 6/2, 40127 Bologna, Italy\label{aff5}
\and
Universit\`a di Salerno, Dipartimento di Fisica "E.R. Caianiello", Via Giovanni Paolo II 132, I-84084 Fisciano (SA), Italy\label{aff8}
\and
INFN -- Gruppo Collegato di Salerno, Sezione di Napoli, Dipartimento di Fisica "E.R. Caianiello", Universit\`a di Salerno, via Giovanni Paolo II, 132 - I-84084 Fisciano (SA), Italy\label{aff10}
}

\date{Received xxx; accepted xxx}


\abstract
{Cluster strong-lensing (SL) models are usually constrained only by the positions of multiple images, discarding most of the information in resolved arcs. The James Webb Space Telescope (JWST) resolves these arcs into numerous multiply imaged knots, providing detailed pixel-level surface-brightness (SB) information that can be used to better constrain the lens mass distribution.}
{We present a JWST-updated SL model of MACS\,J1206.2$-$0847 ($z=0.439$), quantify how the precision and accuracy of the mass model change when the SB of the giant Snake arc ($z=1.0369$) and its counter-image are included, and measure the truncation radii of the cluster galaxies adjacent to the arc.}
{Using JWST F150W2 and F322W2 imaging, with archival photometric and spectroscopic data, we extend the catalogue of spectroscopic multiple images from 82 to 115, including 21 images of seven Snake knots. With \gravity{}, we perform Bayesian inference on a parametric cluster mass model in which five cluster members adjacent to the arc are modelled individually. We first use only the multiple-image positions as constraints (point-like model), and then incorporate $25\,434$ JWST/F150W2 image pixels through a regularised pixelated source reconstruction (extended model).}
{The point-like model reproduces the $115$ images with $\drms=0.36''$ ($0.20''$ for the Snake knots), compared with $0.44$--$0.46''$ for earlier models. Adding the SB reduces the $68\%$ credible intervals of 29 of the 32 mass-model parameters, by a median factor of $\approx2$. The improvement is most pronounced near the arc: the velocity-dispersion uncertainties of the perturbers decrease by factors of $1.2$--$8.3$, while their truncation radii, which are almost unconstrained by image positions alone, are measured with a precision of $8$--$18\%$.} 
{A single JWST arc brings a cluster model into a regime where statistical uncertainties are smaller than the differences between modelling choices, and exposes a tension between position and pixel constraints that points to an insufficiently flexible mass model, to systematics in the SB modelling, or to both. Its SB also provides constraints on the truncation radii of individual cluster galaxies. Further improvements will require the modelling of multiple arcs, more flexible mass parametrisations, and a systematic assessment of the uncertainties associated with different modelling assumptions, all of which are now computationally feasible.}
\maketitle
\nolinenumbers 


\section{Introduction}
\label{sec:intro}

Strong gravitational lensing (SL) by galaxy clusters measures the total projected mass in cluster cores, independently of the dynamical state of the cluster, and it is therefore used for several purposes. 
It maps the distribution of dark matter on scales from the cluster halo down to individual member galaxies~\citep[e.g.][]{Natarajan1997, Grillo2015, Bergamini2019, Meneghetti2020}. 
It magnifies faint high-redshift sources and allows their intrinsic properties to be recovered once the magnification is known~\citep[e.g.][]{Coe2013, Cava2018, Vanzella2021, Williams2023}. 
Strong lensing can also be used to infer cosmological parameters by exploiting the redshift dependence of the lensing geometry or the measured time delays between multiple images of lensed transients~\citep{Caminha2022, Grillo2024, Pascale2025, Suyu2026, Bazzanini2026}. 
All of these applications depend on the precision and the accuracy of the lens model.

Over the past decade, deep multi-band imaging with the \emph{Hubble} Space Telescope (HST) and integral-field spectroscopy with the Multi Unit Spectroscopic Explorer~\citep[MUSE;][]{Bacon2014} on the Very Large Telescope (VLT) have increased the number of spectroscopically confirmed multiple images in individual clusters from a few tens to more than a hundred~\citep[e.g.][]{Bergamini2021, Bergamini2023a, Rihtarsic2025}. 
The resulting parametric models reproduce the observed image positions with root-mean-square (rms) offsets, $\drms$, of a few tenths of an arcsecond.
Compact star-forming knots within resolved arcs, which can be matched one-to-one across multiple images, are particularly effective at pinning down the position of the critical curves locally~\citep{Grillo2016, Bergamini2023a}. 
James Webb Space Telescope~\citep[JWST;][]{Gardner2006, Gardner2023} imaging extends this approach: its resolution and near-infrared sensitivity reveal many more knots and faint images~\citep[e.g.][]{Diego2023, Furtak2023, Gledhill2024, Eid2026}.

Even so, position-based models use only a small fraction of the information available in the data. An extended arc covering thousands of pixels is reduced to the coordinates of a handful of positions. 
Modelling the full surface brightness (SB) of lensed extended sources, which is standard practice in galaxy-scale lensing~\citep[e.g.][]{Suyu2006, Vegetti2012, Birrer2019, Wong2020, Shajib2020, Gu2022, Bolamperti2023, Huang2026a, Huang2026b}, turns each pixel into a constraint on the lensing potential. 
It has, however, only recently become feasible for cluster lenses, because the models involve hundreds of mass components and the arcs span large areas. 
Earlier cluster studies fitted the SB of individual arcs while keeping the cluster-scale mass distribution fixed~\citep[e.g.][]{Eichner2013}. 
\citet{Acebron2024} presented the first model of a cluster-scale lens, SDSS\,J1029$+$2623, in which all the mass parameters were optimised on the extended SB, fitting $\sim$78\,000 HST pixels of a lensed quasar host together with the positions of $26$ point-like images. 
\citet{Schuldt2026a} included $\sim$77\,000 HST pixels of the host galaxy of SN~Refsdal in a model of MACS\,J1149.5$+$2223 and found that the statistical uncertainties of all 34 free parameters decreased by one to two orders of magnitude, largely independently of the relative weighting of the pixel and position terms. 
Both studies found that the fit to the point-like images worsens when the pixels dominate the likelihood, and both faced a substantial computational cost: a single optimisation of the model of~\citet{Acebron2024} required $\sim$100\,GB of memory for $\sim$5 days, and the final Markov chains of~\citet{Schuldt2026a} ran for 96 days. 
Fast lens-modelling codes such as \gravity{}~\citep{Lombardi2024} are designed to overcome this bottleneck.

The galaxy cluster MACS\,J1206.2$-$0847 ($z=0.439$; hereafter MJ1206), part of the Cluster Lensing And Supernova survey with Hubble~\citep[CLASH;][]{Postman2012}, is a natural target for this type of analysis. 
Its core hosts an exceptionally large sample of spectroscopic multiple images, including many close to the brightest cluster galaxy (BCG; \citealt{Caminha2017}, hereafter C17; \citealt{Richard2021}). 
Its member galaxies have measured internal velocity dispersions, which~\citet[][hereafter B19]{Bergamini2019} used to calibrate the subhalo scaling relations, building on the model of~\citet[][hereafter B18]{Bonamigo2018} that includes the hot-gas component. 
MJ1206 also lenses a bright giant arc at $z=1.0369$~\citep{Ebeling2009}, the so-called ``Cosmic Snake'' (hereafter the Snake), whose star-forming clumps have been studied in detail~\citep{Cava2018, DessaugesZavadsky2019}. 
The Snake winds between several bright cluster members, which produce multiple crossings of the critical curve along the arc. 
\citet{Eichner2013} already used the HST SB of this arc and of its counter-image, with the cluster-scale mass fixed, to constrain the truncation radii of the member galaxies next to it, within a lens model based largely on photometrically identified multiple images. 
In the B19 model, the Snake contributes only three images of a single knot.

In this paper we use new JWST Near InfraRed Camera (NIRCam) imaging from the SLICE programme~\citep{Cerny2026} to build an updated SL model of MJ1206 based on JWST data\footnote{While this manuscript was being finalised, an independent team published new JWST-based SL models of \mj{}~\citep{Oguri2026, Allingham2026}, using observations from the VENUS survey (GO-6882; PIs: S.~Fujimoto and D.~Coe). However, the multiple-image catalogue used in these studies has not yet been made publicly available.}, and to fit the JWST pixel-level SB of the Snake and its counter-image jointly with the full set of spectroscopic multiple images. 
We address three questions. 
(i) How much do the new JWST multiple images improve a position-based model? 
(ii) By how much, and for which parameters, does the pixel-level SB of a single arc reduce the statistical uncertainties of a cluster mass model? 
(iii) Are the position-based and SB-based solutions mutually consistent, that is, does the gain in precision come with a gain in accuracy? 
We also use the SB of the Snake to measure the truncation radii of the five cluster members adjacent to the arc, and compare their compactness with that of simulated cluster subhalos~\citep{Meneghetti2020}. 

The paper is organised as follows. We describe the data in Sect.~\ref{sec:data} and the multiple-image catalogue in Sect.~\ref{sec:images}. 
The lens models and the inference are presented in Sect.~\ref{sec:model}, the results of the point-like and extended models in Sects.~\ref{sec:res_pl} and~\ref{sec:res_ext}, and the implications in Sect.~\ref{sec:discussion}. 
We summarise our conclusions in Sect.~\ref{sec:conclusions}. 

Throughout this work, we adopt a fiducial flat $\Lambda$CDM cosmology defined by $H_0=70\,\mathrm{km}\,\mathrm{s}^{-1}\, \mathrm{Mpc}^{-1}$, $\Omega_\mathrm{m}=0.3$, and $\Omega_{\Lambda}=0.7$, unless otherwise stated. 
In this cosmology, an angular separation of $1''$ corresponds to a physical scale of $5.68$\,kpc at the lens redshift ($z_{\mathrm{l}}=0.439$), and to $8.07$\,kpc at the redshift of the Snake ($z_{\mathrm{s}}=1.0369$). 
Uncertainties are given as the 16th and 84th percentiles of the marginalised posteriors. 
All magnitudes are given in the AB system~\citep{Oke1974}. 


\section{Observations}
\label{sec:data}

\subsection{HST imaging}
\label{sec:hst}

MJ1206 was observed with HST as part of CLASH \citep{Postman2012}, in $16$ broadband filters from the near-UV to the near-IR (WFC3/UVIS, ACS/WFC, and WFC3/IR), with one to two orbits per filter. 
The HST data provide the positions of the multiple images of B19 detected in the HST bands (Sect.~\ref{sec:images}) and the F160W magnitudes of the cluster members, which enter the scaling relations of the subhalo population (Sect.~\ref{sec:massmodel}). 
The cluster member catalogue is that of B19, including galaxies down to $m_{\rm F160W}=24$ selected with the method of~\citet{Grillo2015}.

\subsection{Spectroscopy}
\label{sec:spec}

The CLASH-VLT programme~\citep{Rosati2014} measured $\sim$2700 redshifts with VLT/VIMOS over $\sim$400\,arcmin$^2$ around MJ1206, including $\sim$600 cluster members~\citep{Biviano2013}. 
The cluster core was observed with the MUSE integral-field spectrograph~\citep{Bacon2014} under ESO programmes 095.A-0181(A) and 097.A-0269(A) (PI: J.~Richard). 
The three pointings cover 2.63\,arcmin$^2$ with 25 exposures of 1800\,s, for a total depth of 8.5\,h in the central $\sim$0.5\,arcmin$^2$ and $\sim$4\,h elsewhere. 
The spatial sampling is $0.2''$, the wavelength range $4750$--$9350$\,\AA, and the seeing $\approx0.6''$. 
The data reduction and the redshift measurements are described in C17. 
The MUSE data provide the redshifts of all the multiple-image families of B19, including ten Lyman-$\alpha$ emitters that are not detected in the HST images (C17). 
They also provide the stellar velocity dispersions of $58$ cluster members, which were used by B19 to calibrate the subhalo scaling relations. 
These measurements have been re-analysed by us following the methodology described in~\citet{Granata2026}. 
We have measured the line-of-sight stellar velocity dispersion of a larger sample of $65$ cluster members, using weighted cube obtained with the surface brightness of the members in the HST F814W band. 
The uncertainty has been estimated following Appendix A of~\citet{Granata2026}. 
We selected a sample of $57$ early-type members and used their velocity dispersions to calibrate the scaling relations that describe the cluster members in our model (Sect.~\ref{sec:massmodel}), together with the individual velocity dispersions of four of the five members adjacent to the Snake (Sect.~\ref{sec:perturbers}).
The full kinematic catalogue is shown in Appendix~\ref{app:granata26}. 

\subsection{JWST/NIRCam imaging}
\label{sec:jwst}

MJ1206 was observed with NIRCam~\citep{Rieke2023} on board JWST as part of the Strong LensIng and Cluster Evolution survey (SLICE; PID: $5594$, PI: G.~Mahler; \citealt{Cerny2026}). 
SLICE images each cluster in the two extra-wide filters F150W2 and F322W2, with an exposure time per filter of $1836\,\rm{s}$~\citep{Cerny2026}. 
This exposure time was chosen to reach a signal-to-noise ratio of $\approx 3$ for a point source of $29\,\mathrm{mag}$~\citep{Cerny2026}. 
For the SB modelling we used the F150W2 Level 3 data product from MAST, sampled with a pixel scale of $0.03''\,\mathrm{pixel}^{-1}$; the F322W2 image has a pixel scale of $0.06''\,\mathrm{pixel}^{-1}$. 
The error map used in the SB modelling was derived from the ERR/WHT FITS extension. 
An RGB image of MJ1206, constructed using these two JWST observations together with archival HST data, is shown in Figure~\ref{fig:rgb}. 

The F150W2 filter covers $\approx 1.0$--$2.4\,\mu\mathrm{m}$, that is, $\approx 0.5$--$1.2\,\mu\mathrm{m}$ in the rest frame of the Snake ($z=1.0369$). 
Of the two available JWST bands, it offers the finer sampling and the narrower Point-Spread Function (PSF). 
We therefore used F150W2 for the SB modelling. F322W2 is used for the identification of the multiple images through their colours and for the a posteriori reconstruction of the source (Sect.~\ref{sec:snake_rec}). 

The field contains only one unsaturated, isolated star suitable for building an empirical PSF. 
We therefore model the F150W2 PSF as a circular Gaussian with a nominal Full Width at Half Maximum (FWHM) of\footnote{\url{https://jwst-docs.stsci.edu/jwst-near-infrared-camera/nircam-performance/nircam-point-spread-functions}} $0.045''$. 
The limitations of this approximation are discussed in Sect.~\ref{sec:systematics}. 


\section{Multiple images}
\label{sec:images}

\subsection{The updated catalogue}
\label{sec:catalogue}

Our starting point is the catalogue of B19, which follows C17 and B18. It contains $82$ multiple images of $27$ background sources with secure spectroscopic redshifts in the range $1.01\le z\le6.06$. 

\begin{figure*}[ht!]
    \centering
    \figph{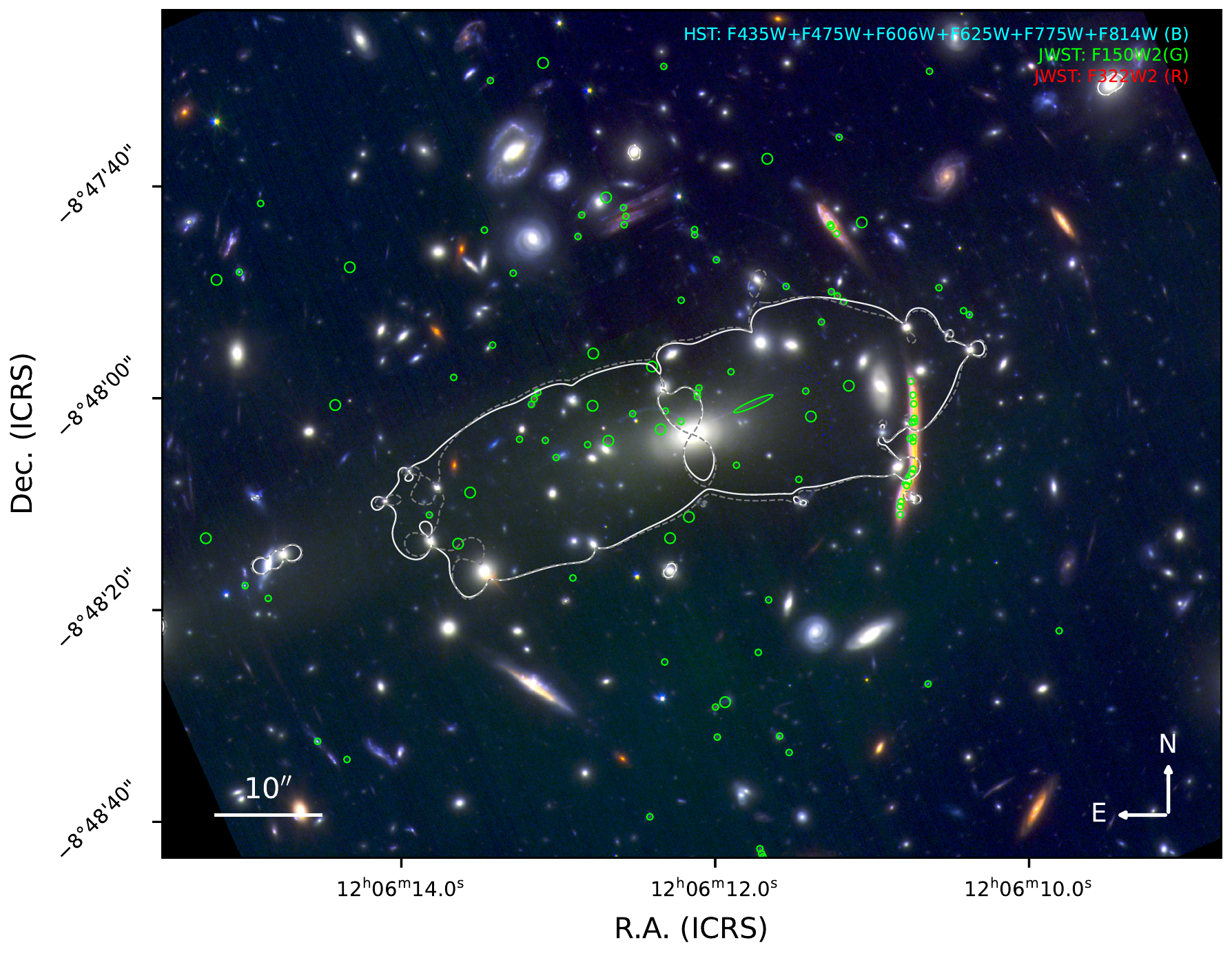}{0.95\textwidth}{9cm}
    \caption{
    JWST and HST colour-composite image of \mj{}, covering a field of $80''\times100''$. 
    The blue channel combines the HST F435W, F475W, F606W, F625W, F775W, and F814W filters, while the green and red channels show the JWST F150W2 and F322W2 filters, respectively. 
    The field is centred on the BCG at $\mathrm{RA}=12^{\rm h}$06$^{\rm m}$12.15$^{\rm s}$, $\mathrm{Dec}=-08\degr48'03.4''$ (B19). 
    Green regions indicate the multiple-image positions used to constrain the lens model, with their sizes representing the adopted positional uncertainties. 
    The white solid line traces the critical curve of the best-fit point-like model at the Snake redshift ($z=1.0369$), while the grey dashed line traces that of the best-fit extended model.  
    }
    \label{fig:rgb}
\end{figure*}

Members of our team inspected the JWST F150W2 and F322W2 images visually, using the predictions of the B19 model to locate candidate counter-images. 
The identification relied on colour, morphology, and parity. 
We identified 33 new multiple images (see Table~\ref{tab:catalogue}):
\begin{itemize}
\item 18 images of six new knots of the Snake (knots 2.2, 2.3, 2.4, 2.5, 2.6, and 2.8; Sect.~\ref{sec:snake}), at the MUSE redshift of the Snake arc, $z=1.0369$;
\item 5 images of a second knot (14.2) of source 14, at the MUSE redshift $z=3.7531$;
\item 10 images of two knots (28.1 and 28.2) of a new source at MUSE redshift $z=2.5371$ from C17, which was not included in B19.
\end{itemize}
The redshifts of the knots are those of their spectroscopically confirmed parent sources, so all multiple images have spectroscopic redshifts. 
The final catalogue therefore contains $N_{\rm im}=115$ images belonging to 36 knot-level families and to $28$ distinct background sources, spanning $1.01\le z\le6.06$. 
Figure~\ref{fig:rgb} shows the positions of the multiple images. 

The positions of the new images were measured on the F150W2 image. 
Nine images that B19 measured on MUSE data only (13a--d, 17a--b, 21a, 21d, and 24c) are clearly detected in the JWST F150W2 image, and we re-measured their positions there. 
The remaining B19 positions were refined on the JWST F150W2 image; the refined positions differ from those of B19 by a median of $0.05''$. 

We adopted a positional uncertainty of $0.3''$ for multiple images detected in HST or JWST imaging, and of $0.5''$ for images detected only in MUSE. 
For three images we adopt elliptical uncertainties that follow the image elongation: two knots in the Snake (2.6a--b), and the radially extended image 4b. 
These values differ from those adopted by C17 and B19 ($0.5''$ for HST and $1''$ for MUSE detections, then rescaled so that the best-fit $\chi^2$ is close to the number of degrees of freedom, d.o.f.), so the $\chi^2$ values of our models cannot be compared directly with theirs (Sect.~\ref{sec:res_pl}). 

\subsection{The Snake arc}
\label{sec:snake}

\begin{figure}[ht!]
    \centering
    \figph{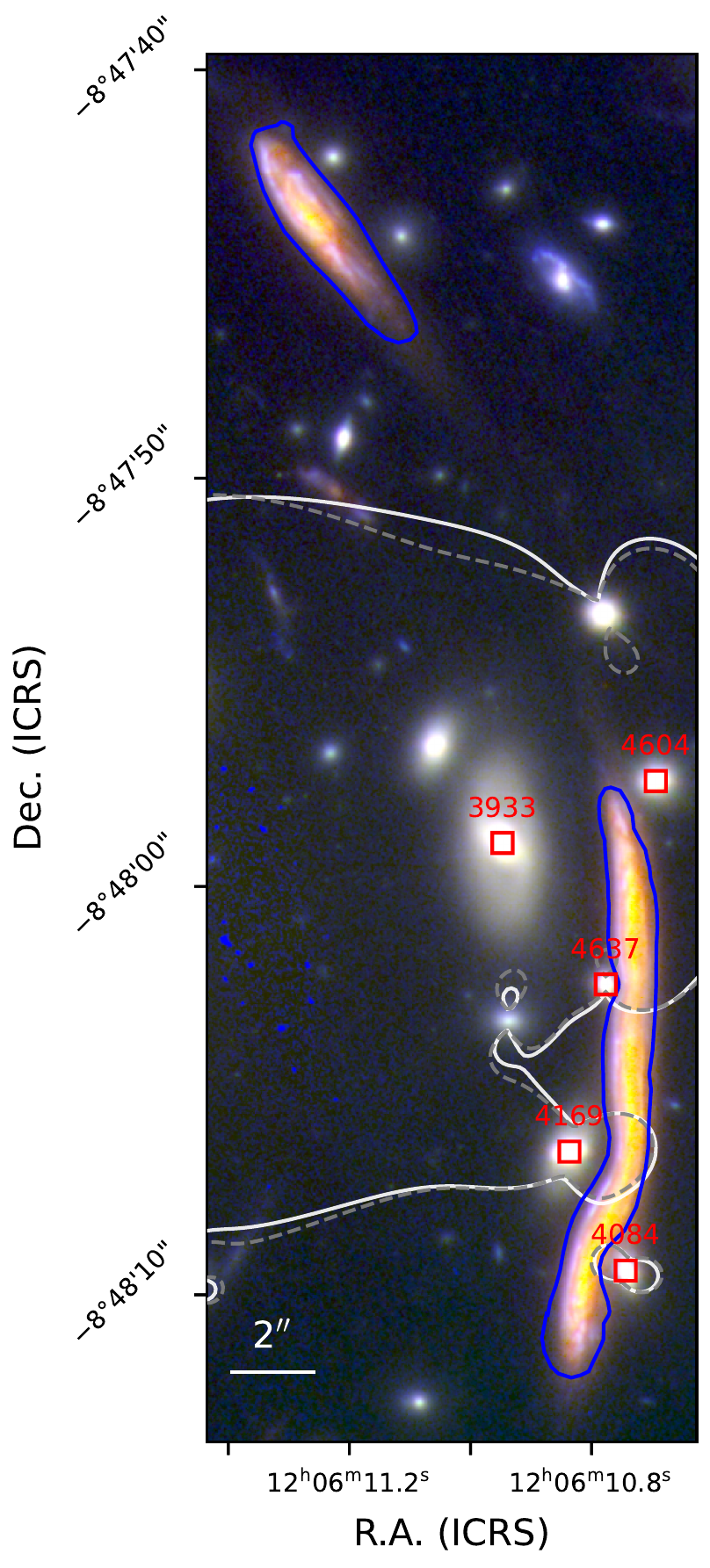}{\hsize}{4cm}
    \caption{
    Zoom-in of Fig.~\ref{fig:rgb} showing the Snake arc and its counter-image ($12''\times34''$). 
    Blue contours show the masks that enclose the F150W2 $\Npix=25\,434$ pixels used in the extended model. 
    The five cluster members optimised outside the scaling relations are labelled with their IDs, and marked with red squares (see Table~\ref{tab:perturbers}). 
    The white solid line traces the critical curve of the best-fit point-like model at the Snake redshift ($z=1.0369$), while the grey dashed line traces that of the best-fit extended model. 
    }
    \label{fig:snake}
\end{figure}

The Snake~\citep{Ebeling2009, Cava2018} is a tangential arc located $\approx20\arcsec$ west of the BCG. 
It is elongated in the north-south direction, and its knots span $\approx12.6''$ ($\approx$72\,kpc in the lens plane). 
A counter-image lies $\approx23''$ north-west of the BCG (images 2.1a, 2.2a, and 2.8a; Fig.~\ref{fig:snake}). 
The Snake arc threads between five bright cluster members (IDs 4604, 3933, 4169, 4084, and 4637; Table~\ref{tab:perturbers}), which correspond to galaxies G1, G2, G4, G5, and G3 of~\citet{Eichner2013}, respectively. 
Their projected distances from the centroid of the arc knots range from $1.7''$ to $7.8''$ (10--44\,kpc), and the knot image closest to each of them lies at $0.5''$--$2.9''$. 
These galaxies bend and split the arc into several merging images with multiple critical-curve crossings, which produces for instance the four-image configurations of knots 2.3 and 2.4 and the image pairs of knots 2.5 and 2.6 (see Fig.~\ref{fig:snake}).

In the B19 catalogue, the Snake contributes only three images of a single knot (2.1a--c). 
The JWST F150W2 image resolves many compact knots along the arc. 
We identify a total of 21 images of 7 knots, of which 18 are new, belonging to 6 new knots. 
\citet{Cava2018} identified star-forming clumps along the Snake arc in HST imaging, and~\citet{Eichner2013} used the HST SB of the arc and of its counter-image to constrain the truncation radii of the nearby members. 
For the SB modelling (Sect.~\ref{sec:extended}), we defined two masks on the F150W2 image, enclosing the Snake and its counter-image. Together, they contain $\Npix=25\,434$ pixels.

\section{Strong-lensing modelling}
\label{sec:model}

In this section, we describe the SL mass parametrisations of MJ1206 adopted in our work. 
All models were built and sampled with \gravity{} \citep{Lombardi2024}, a lens-modelling code written in Julia, implementing a full Bayesian framework for the parametric reconstruction of the total mass distribution. 
We present two models that share the same mass parametrisation and priors and differ in the likelihood and in the data set. 
The point-like model is constrained by the positions of the 115 multiple images (Sect.~\ref{sec:pointlike}). 
The extended model also fits the SB of the Snake and its counter-image (Sect.~\ref{sec:extended}). 

The posterior distributions of the model parameters were sampled using the non-reversible parallel-tempering algorithm implemented in \texttt{Pigeons.jl}~\citep{Syed2022, Surjanovic2022, Surjanovic2023}, and the affine-invariant ensemble sampler \texttt{emcee}~\citep{Goodman2010, ForemanMackey2013}. 
All lens-model optimisations were performed in the ``simplified image-plane'' configuration; we refer the reader to~\citet{Lombardi2024} for details of this implementation. 

\subsection{Mass parametrisation}
\label{sec:massmodel}

Following C17, B18, and B19, who performed the lens modelling with \texttt{LensTool}~\citep{Kneib1996, Jullo2007}, we describe the total lensing potential of \mj{} as the sum of cluster-scale, galaxy-scale, hot-gas, and external-shear contributions:
\begin{equation}
    \phi_{\rm tot}=\sum_{i=1}^{3}\phi^{\rm halo}_i+\sum_{j=1}^{253}\phi^{\rm gal}_j+\sum_{k=1}^{5}\phi^{\rm pert}_k+\sum_{l=1}^{3}\phi^{\rm gas}_l+\phi_{\rm shear}.
    \label{eq:phitot}
\end{equation}

\paragraph{Cluster-scale halos.} 
The three cluster-scale dark-matter halos are described by non-singular isothermal ellipsoids, that is, Pseudo-Isothermal Elliptical Mass Distributions~\citep[PIEMD;][]{Kassiola1993} with truncation radius set to infinity. 
In \gravity, their projected surface mass density is parametrised as~\citep{Keeton2001}
\begin{equation}
    \Sigma_{\rm halo}(R)=\frac{\sigma_0^2}{2G}\,\frac{1}{\sqrt{R^2+r_{\rm core}^2}},
\label{eq:piemd}
\end{equation}
where $\sigma_0$ is the velocity-dispersion parameter, $r_{\rm core}$ is the core radius, $G$ is the gravitational constant, and $R(x,y;q,\theta)$ is an elliptical radius with axis ratio $q$ and position angle $\theta$. 
This mass profile is described by six free parameters: the lens centroid, $(x,y)$, the central velocity dispersion, $\sigma_0$, the core radius, $r_{\rm core}$, the axis ratio, $q$, and the position angle, $\theta$, measured clockwise from the north. 

\paragraph{Cluster members.} 
Following B19, the member galaxies (dark matter plus baryons) were included in the lens model as subhalos described by circular dual Pseudo-Isothermal Elliptical profiles \citep[dPIE;][]{Limousin2005, Eliasdottir2007} with vanishing core radius ($r_{\rm core}=0$):
\begin{equation}
    \Sigma_{\rm gal}(R)=\frac{\sigma_0^2}{2G}\Bigg(\frac{1}{R}-\frac{1}{\sqrt{R^2+r_{\rm cut}^2}}\Bigg),
    \label{eq:dpie}
\end{equation}
where $r_{\rm cut}$ is the truncation radius. 
The projected mass enclosed within $R$ is
    \begin{equation}
    M(<R)=\frac{\pi\sigma_0^2}{G}\left(R+r_{\rm cut}-\sqrt{R^2+r_{\rm cut}^2}\right),
    \label{eq:mR}
\end{equation}
which tends to the singular-isothermal value $\pi\sigma_0^2R/G$ for $R\ll r_{\rm cut}$ and to the finite total mass $M_{\rm tot}=\pi\sigma_0^2r_{\rm cut}/G$ for $R\gg r_{\rm cut}$ (B19). 

To significantly reduce the dimensionality of the parameter space, we scaled the total mass properties of the cluster-member galaxies with their near-infrared luminosities, which serve as a robust proxy for stellar mass~\citep[e.g.][]{Grillo2015}. 
Following~\citet{Brainerd1996, Natarajan1997, Jullo2007}, the velocity dispersion, $\sigma_{0,i}$, and truncation radius, $r_{\mathrm{cut},i}$, of the $i$-th cluster member (including the BCG) are related to its HST F160W luminosity, $L_i$, through power laws as 
\begin{equation} 
    \sigma_{0,i}= \sigma_{0}^{\mathrm{ref}} \left(\frac{L_i}{L_0} \right)^{\alpha} \,, \quad r_{\mathrm{cut},i}= r_{\rm cut}^{\rm ref} \left( \frac{L_i}{L_0} \right)^{\beta_{\mathrm{cut}}} 
    \label{eq:scaling} \, , 
\end{equation}
where $L_0$ is the luminosity of a reference galaxy, chosen to be the BCG, with $m_{\mathrm{F160W}}=17.185$, as in B19. 
The dPIE parameters of the 253 cluster members follow these scaling relations. 
Only the two normalisations are thus the free parameters describing the cluster members. 

\begin{figure}
    \centering
    \figph{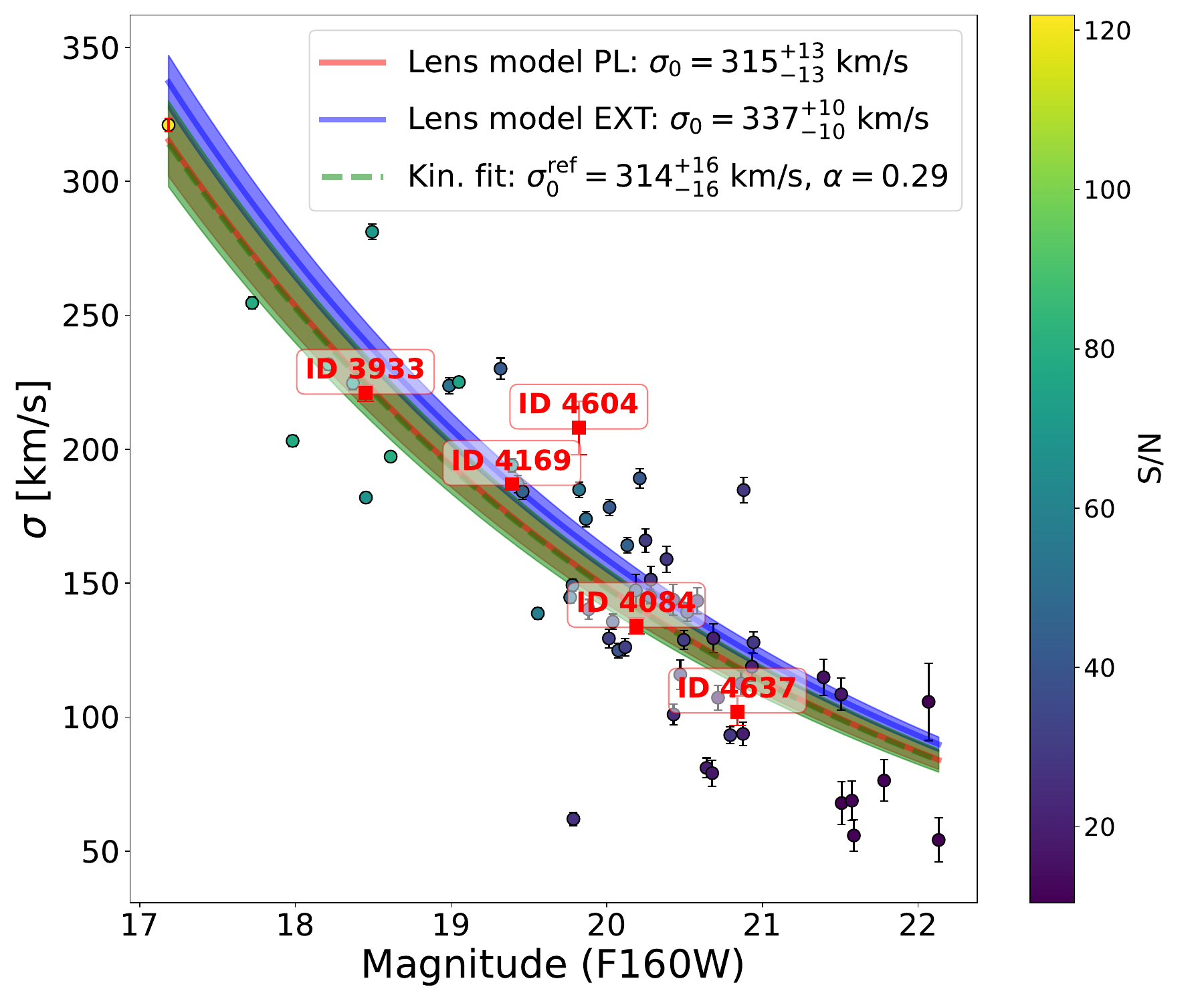}{\hsize}{8cm}
    \caption{Calibration of the Faber--Jackson relation for the cluster members. The circles show the measured stellar velocity dispersions of 57 bright cluster galaxies as a function of their total HST F160W magnitude. Points are colour-coded by the average spectral signal-to-noise ratio. The reference galaxy used in the scaling relation is the BCG ($\sigma_\mathrm{BCG} = 321.0 \pm 2.4\,\mathrm{km}\,\mathrm{s}^{-1}$, $m_{\mathrm{F160W}}=17.2$). The green dashed line and shaded region show the median $\sigma_0$--$\mathrm{F160W}$ relation and its $68\%$ confidence interval derived from the stellar kinematic measurements. The red and blue solid lines and shaded regions show the corresponding relation predicted by the SL point-like and extended model, respectively. The five red squares show the five Snake perturbers optimised outside the scaling relations, at the median velocity dispersions of the extended model.}
    \label{fig:scalingrel}
\end{figure}

Following~\citet{Bergamini2019} and~\citet{Granata2025, Granata2026}, we used the measured central stellar velocity dispersions of $57$ cluster members to calibrate the $\sigma_0$--$L$ relation by fitting $\sigma_{0}^{\mathrm{ref}}$ and $\alpha$ (see Fig.~\ref{fig:scalingrel}), obtaining $\alpha=0.29\pm0.02$, $\sigma_0^{\rm ref} = 314 \pm 16 \,\mathrm{km}\,\mathrm{s}^{-1}$, and an intrinsic scatter around the scaling relation of $\Delta \sigma_0^{\rm ref} = 30 \pm 3 \,\mathrm{km}\,\mathrm{s}^{-1}$. 
A total mass-to-light ratio scaling as $M_{\rm tot}/L\propto L^{\gamma}$ for the cluster member population implies $\beta_{\rm cut}=\gamma-2\alpha+1$ (B19). 
Thus, adopting a total mass-to-light ratio slope of $\gamma=0.2$, which is consistent with the fundamental plane~\citep{Faber1987, Bender1992}, we obtained a value of $\beta_{\mathrm{cut}}=0.62$. 
We thus impose in the lens model a Gaussian prior on $\sigma_0^{\rm ref}$ with mean 314\,km\,s$^{-1}$ and standard deviation 16\,km\,s$^{-1}$, and a flat prior on $r_{\rm cut}^{\rm ref}$ from $1''$ to $10''$. 
As in B19, no intrinsic scatter is included in the scaling relations.

\paragraph{Hot gas.} 
The hot intra-cluster gas is described by three elliptical dPIE mass profiles, whose parameters were fitted to the \emph{Chandra} X-ray SB by B18. We keep them fixed at the values reported in B19 (see Table~\ref{tab:gas}). 

\begin{table}
\caption{Fixed hot-gas components (elliptical dPIE) from B18, as reported in B19.}
\label{tab:gas}
\centering
\small
\setlength{\tabcolsep}{3.5pt}
\begin{tabular}{lrrrrrrr}
\hline\hline\noalign{\smallskip}
 & $x$ & $y$ & $e$ & $\theta$ & $\sigma_{\rm LT}$ & $r_{\rm core}$ & $r_{\rm cut}$ \\
 & (\arcsec) & (\arcsec) & & (deg) & (km\,s$^{-1}$) & (\arcsec) & (\arcsec) \\
\noalign{\smallskip}\hline\noalign{\smallskip}
Gas 1 & 3.11 & $-6.34$ & 0.12 & $-0.71$ & 452.2 & 63.29 & 403.05 \\
Gas 2 & $-13.50$ & $-7.24$ & 0.50 & $-113.57$ & 342.3 & 40.53 & 43.94 \\
Gas 3 & 3.31 & 2.04 & 0.58 & $-169.20$ & 186.9 & 8.24 & 68.57 \\
\noalign{\smallskip}\hline
\end{tabular}
\tablefoot{Parameters in the \texttt{LensTool} convention of B19: offsets from the BCG, $(x,y)$, ellipticity $e=(a^2-b^2)/(a^2+b^2)$, position angle measured from west towards north, $\theta$, fiducial velocity dispersion $\sigma_{\rm LT}=\sigma_0/\sqrt{3/2}$, core and truncation radii, $r_{\rm core}$ and $r_{\rm cut}$.}
\end{table}

\paragraph{External shear.} 
A residual shear component, with free strength $\gamma$ and angle $\theta_{\gamma}$, accounts for mass outside the modelled region and along the line of sight. 

\paragraph{Differences from B19.} The mass model follows B19, with the following differences. 
\begin{enumerate}
    \item The five members adjacent to the Snake are removed from the scaling relations and optimised as independent spherical dPIE (Sect.~\ref{sec:perturbers}). 
    \item  The member-galaxy scaling relations are calibrated with our updated kinematic analysis following the methods by~\citet{Granata2026}. 
    \item The multiple image positions and positional uncertainties have been updated (Sect.~\ref{sec:catalogue}). 
\end{enumerate}

The model has a total of $N_{\rm par}=32$ free parameters: 18 for the cluster-scale halos, two for the scaling relations, ten for the five perturber cluster-members, and two for the external shear. 
It thus has ten more than the 22 of B19.

\subsection{The five Snake perturbers}
\label{sec:perturbers}

The cluster members with IDs 4604, 3933, 4169, 4084, and 4637 (see Table~\ref{tab:perturbers} and Fig.~\ref{fig:snake}) lie close in projection to the Snake arc, between $1.7\arcsec$ and $7.8\arcsec$ from the centroid of the Snake knots. 
Their deflection fields determine where the critical curve crosses the arc and hence the multiplicity and the relative positions of the knot images. 

In a model with scaling relations, their masses are fixed by their luminosities through Eq.~(\ref{eq:scaling}). 
However, we measured an intrinsic scatter of approximately $30 \, \mathrm{km} \, \mathrm{s}^{-1}$ in the velocity dispersion at fixed magnitude, so individual galaxies can deviate from the scaling relations by amounts that matter for the configuration of the Snake. 
We therefore model the five members as circular dPIEs (Eq.~\ref{eq:dpie}) with $r_{\rm core}=0$, fixed at their observed positions, with free $\sigma_0$ and $r_{\rm cut}$. 
For $\sigma_0$ we adopt Gaussian priors centred on the central stellar velocity dispersions measured with MUSE~\citep{Granata2025,Granata2026}, with widths equal to four times the measurement uncertainties (see Table~\ref{tab:perturbers}); member 4637 has no such measurement\footnote{\citet{Eichner2013} did not include this galaxy (their G3) in their member catalogue, because of their photometric redshift measurement ($z=0.53\pm0.04$).}, therefore we adopted a uniform prior between $20$ and $250$\,km\,s$^{-1}$. 
These Gaussian priors remain informative while allowing for the systematic difference between the aperture-averaged, line-of-sight velocity dispersion and the dPIE velocity dispersion parameter. 
For $r_{\rm cut}$ we adopt flat priors between $0.1''$ and $10''$ (0.6--57\,kpc). 
The five members are removed from the scaling-relation population, which therefore contains 253 of the 258 members of B19.

\begingroup
\setlength{\tabcolsep}{4pt}       
\renewcommand{\arraystretch}{1.1}
\begin{table*}
\caption{The five cluster members close to the Snake arc that are optimised outside the scaling relations.} 
\label{tab:perturbers}
\centering
\small
\begin{tabular}{lccc|ccc|ccc}
\hline\hline\noalign{\smallskip}
ID & RA & Dec & $m_{\rm F160W}$ & Prior: $\sigma_0$ & $\sigma_{0}^{\rm pl}$ & $\sigma_{0}^{\rm ext}$ & Prior: $r_{\rm cut}$ & $r_{\rm cut}^{\rm pl}$ & $r_{\rm cut}^{\rm ext}$ \\
 & (deg) & (deg) & (mag) & (km\,s$^{-1}$) & (km\,s$^{-1}$) & (km\,s$^{-1}$) & (arcsec) & (arcsec) & (arcsec) \\
\noalign{\smallskip}\hline\noalign{\smallskip}
$4604$ & $181.5445590$ & $-8.7992826$ & $19.82$ & $\mathcal{N}(184.9,11.4)$ & $182^{+11}_{-12}$ & $208^{+10}_{-10}$ & $\mathcal{U}[0.1,10]$ & $0.4^{+1.5}_{-0.2}$ & $0.31^{+0.04}_{-0.03}$ \\
$3933$ & $181.5456136$ & $-8.7997041$ & $18.45$ & $\mathcal{N}(182.0,7.7)$  & $182^{+7}_{-7}$   & $221^{+3}_{-3}$   & $\mathcal{U}[0.1,10]$ & $4.6^{+3.2}_{-2.2}$ & $3.8^{+0.3}_{-0.3}$    \\
$4169$ & $181.5451526$ & $-8.8018036$ & $19.39$ & $\mathcal{N}(194.0,10.1)$ & $189^{+11}_{-11}$ & $187^{+2}_{-2}$   & $\mathcal{U}[0.1,10]$ & $1.8^{+1.9}_{-0.5}$ & $1.8^{+0.1}_{-0.1}$    \\
$4084$ & $181.5447656$ & $-8.8026132$ & $20.19$ & $\mathcal{N}(147.3,23.4)$ & $145^{+24}_{-27}$ & $134^{+3}_{-3}$   & $\mathcal{U}[0.1,10]$ & $0.8^{+1.0}_{-0.4}$ & $1.04^{+0.08}_{-0.09}$ \\
$4637$ & $181.5449026$ & $-8.8006661$ & $20.84$ & $\mathcal{U}[20,250]$     & $76^{+30}_{-21}$  & $102^{+6}_{-5}$   & $\mathcal{U}[0.1,10]$ & $5.0^{+3.5}_{-3.9}$ & $0.46^{+0.08}_{-0.08}$ \\
\noalign{\smallskip}\hline
\end{tabular}
\tablefoot{
    $m_{\rm F160W}$ is the HST F160W magnitude, i.e.\ the quantity that would set $\sigma_0$ and $r_{\rm cut}$ through Eq.~(\ref{eq:scaling}) if the galaxy followed the scaling relations. 
    ``Prior: $\sigma_0$'' gives the centre and width of the Gaussian prior for the velocity dispersion, with width equal to four times the measurement uncertainty; for member 4637 the prior is flat, since no stellar velocity dispersion measurement is available for this galaxy. 
    ``Prior: $r_{\rm cut}$'' gives the prior on the truncation radius, assumed uniform in the specified interval. 
}
\end{table*}
\endgroup

\subsection{Point-like likelihood}
\label{sec:pointlike}

The position term of the likelihood is defined in the image plane as
\begin{equation}
    \chipl(\vect{\xi})=\sum_{j=1}^{N_{\rm fam}}\sum_{i=1}^{N_{\rm im}^{j}}\left[\vect{x}^{\rm obs}_{i,j}-\vect{x}^{\rm pred}_{i,j}(\vect{\xi},\vect{\beta}_j)\right]^{\rm T}\mat{C}_{i,j}^{-1}\left[\vect{x}^{\rm obs}_{i,j}-\vect{x}^{\rm pred}_{i,j}(\vect{\xi},\vect{\beta}_j)\right],
    \label{eq:chipl}
\end{equation}
where $\vect{\xi}$ are the lens mass model parameters and $\vect{\beta}_j$ is the source position of family $j$. 
The vectors $\vect{x}^{\rm obs}_{i,j}$ and $\vect{x}^{\rm pred}_{i,j}$ are the observed and model-predicted positions of image $i$ of family $j$, and $\mat{C}_{i,j}$ is the $2\times2$ covariance matrix of the observed position. 
With $N_{\rm im}=115$ images in $N_{\rm fam}=36$ knot families, the model has $N_{\rm con}^{\rm pl} = 230$ constraints and $N_{\rm free}=N_{\rm par}+2 N_{\rm fam}=104$ free parameters (lens parameters and source positions), leaving $N_{\rm dof}=126$ degrees of freedom. 
The likelihood is $\mathcal{L}_{\rm pl}\propto\exp(-\chipl/2)$.

\subsection{Extended surface-brightness likelihood}
\label{sec:extended}

Gravitational lensing conserves surface brightness, and therefore $I(\vect{x})=I_{\rm s}(\vect{\beta})$~\citep{Schneider1992}, where $I$ and $I_{\rm s}$ are the SB distributions in the image and source planes. This property can be used in SL models by requiring that conjugate points (i.e.~positions $\vect{x}_i$ on the image plane that are mapped to the same source position $\vect{\beta}$) have, in the absence of a PSF, compatible SB.

For this paper, we adopt a pixelated representation of the source surface brightness. 
After pixelating the image and source planes, their SB distributions can be represented by the vectors $\vect{d}$ and $\vect{s}$, respectively, which generally have different dimensions. 
Because of SB conservation, the lensed image of a sum of sources is the sum of their lensed images, and rescaling the source rescales its images by the same factor. 
Thus, lensing acts as a linear operator, and the pixelated image and source are related through a matrix $\mat{L}$, such that the predicted lensed image can be written as a linear function of the source pixel intensities~\citep[e.g.,][]{Warren2003, Dye2004, Treu2004, Koopmans2005, Brewer2006, Suyu2006, Vegetti2009, Keeton2010},
\begin{equation}
    \vect{d}_{\rm pred}=\mat{L}(\vect{\xi})\,\vect{s}, 
    \label{eq:linear}
\end{equation}
where $\vect{s}$ contains the intensities of the $N_{\rm s}$ source pixels. 
The operator $\mat{L}=\mat{B}\,\mat{L}_0(\vect{\xi})$ combines the lensing operator $\mat{L}_0$, which, for a given mass model, maps each image pixel to the source plane through the lens equation, with the PSF convolution operator $\mat{B}$. 
For given $\vect{\xi}$ and regularisation parameter $\lambda$, the most probable source $\vect{s}_{\rm MP}$ minimises
\begin{equation}
    \chiext(\vect{s};\vect{\xi},\lambda)=\left(\vect{d}_{\rm obs}-\mat{L}\vect{s}\right)^{\rm T}\mat{C}_{\rm D}^{-1}\left(\vect{d}_{\rm obs}-\mat{L}\vect{s}\right)+\lambda\,\vect{s}^{\rm T}\mat{H}^{\rm T}\mat{H}\,\vect{s},
    \label{eq:chiext}
\end{equation}
where $\vect{d}_{\rm obs}$ contains the $\Npix$ observed F150W2 intensities within the masks, whose uncertainties are described by the covariance matrix $\mat{C}_{\rm D}$, and $\mat{H}$ is the (curvature) regularisation operator~\citep{Suyu2006}. 
The regularisation term $\lambda R(\vect{s})=\lambda\,\vect{s}^{\rm T}\mat{H}^{\rm T}\mat{H}\,\vect{s}$ acts as a prior that favours smooth sources and makes the otherwise under-constrained inversion well behaved. 
A more in-depth discussion of the implementation of the extended SB modelling in \gravity{} will be presented in Lombardi et al.~(in prep.).

The source $\vect{s}$ is reconstructed on a grid of $90\times90$ pixels ($N_{\rm s}=8100$). 
The regularisation parameter $\lambda$ is sampled together with the lens parameters, with a broad flat prior (cf.~Table~\ref{tab:posteriors}).

\paragraph{Relative weighting.} 
The number of pixel constraints, $\Npix=25\,434$, vastly exceeds the number of positional constraints, $N_{\rm con}^{\rm pl} = 230$, by a factor of $\approx110$. 
If the two terms are simply added, the pixels would dominate the total $\chi^2$, while the other multiple images contribute little. 
As in~\citet{Schuldt2026a}, who explored several relative weightings of the two terms, we control the weight of the pixel term by rescaling its covariance as $\mat{C}_{\rm D}\rightarrow f^2\mat{C}_{\rm D}$. 
We adopt $f=10$, close to 
\begin{equation}
    f=\left(\frac{\Npix}{N_{\rm con}^{\rm pl}}\right)^{1/2} \, .
    \label{eq:f}
\end{equation}
The pixel term then contributes, in aggregate, as many effective constraints as the $230$ image coordinates when the residuals are at the noise level. 
This choice of $f$ is heuristic. 
Equivalently, the total $\chi^2$ is
\begin{equation}
    \chi^2_{\rm tot}(\vect{\xi},\lambda)=\chipl(\vect{\xi})+w\,\chiext(\vect{\xi},\lambda),\qquad w=f^{-2} = 10^{-2},
    \label{eq:chitot}
\end{equation}
where $\chiext$ is computed with the original error map.

The joint posterior distribution is
\begin{equation}
    P(\vect{\xi},\lambda\,|\,\vect{x}^{\rm obs},\vect{d})\propto\exp\left(-\tfrac{1}{2}\chi^2_{\rm tot}\right)P(\vect{\xi})\,P(\lambda),
    \label{eq:post}
\end{equation}
where $P(\vect{\xi})$ and $P(\lambda)$ denote the priors listed in Table~\ref{tab:posteriors}. For parameters constrained primarily by the pixel data, that is, when the contribution of $\chipl$ is negligible, the posterior width scales approximately as\footnote{Under the Laplace approximation~\citep{Tegmark1997, Mackay2003}, the posterior covariance matrix is given by the inverse Hessian of the negative log-posterior~\citep{Suyu2006}. 
For a single parameter, this reduces to the variance being the inverse local curvature. 
Therefore, because the pixel-likelihood curvature scales linearly with $w$, the posterior widths of pixel-dominated parameters scale approximately as $w^{-1/2}$. This scaling is approximate: it assumes a locally Gaussian posterior and that the pixel likelihood dominates over the positional constraints, priors, degeneracies, and regularisation.} $w^{-1/2}$. 
We discuss the implications in Sect.~\ref{sec:systematics}. 

With the extended SB constraints, the model has $N_{\rm con}=230+25\,434=25\,664$ constraints. 
If every source pixel is counted as a free parameter, it has $N_{\rm free}=105+8100=8205$ (including $\lambda$) and thus $N_{\rm dof}=17\,459$. 
Because of the regularisation, the effective number of source degrees of freedom is smaller than $N_{\rm s}$~\citep{Suyu2006}, and $17\,459$ is therefore a lower limit on $N_{\rm dof}$. 


\section{Results I: the point-like JWST model}
\label{sec:res_pl}

\begin{figure}
    \centering
    \figph{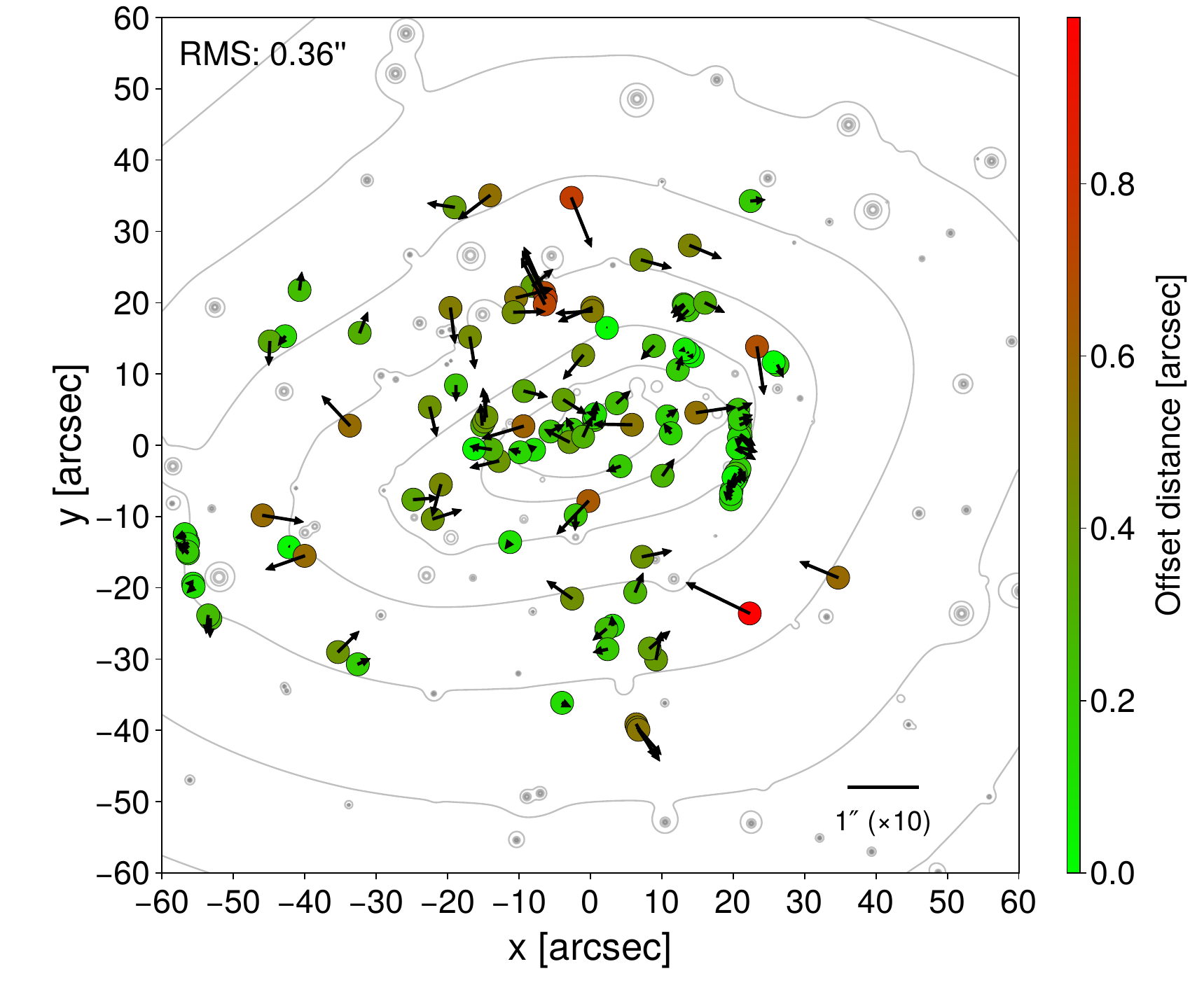}{\hsize}{8cm}
    \caption{Positional offsets between observed and model-predicted positions of the 115 multiple images in the point-like model. Arrows point from the observed to the predicted position, magnified by a factor of ten for visual clarity; colours encode the size of the offset. The grey contours show the total projected mass distribution obtained from the best-fitting lens model. Coordinates in arcseconds are relative to the BCG of MJ1206 at $(0,0)$.}
    \label{fig:offsets}
\end{figure}

\begin{figure}
    \centering
    \figph{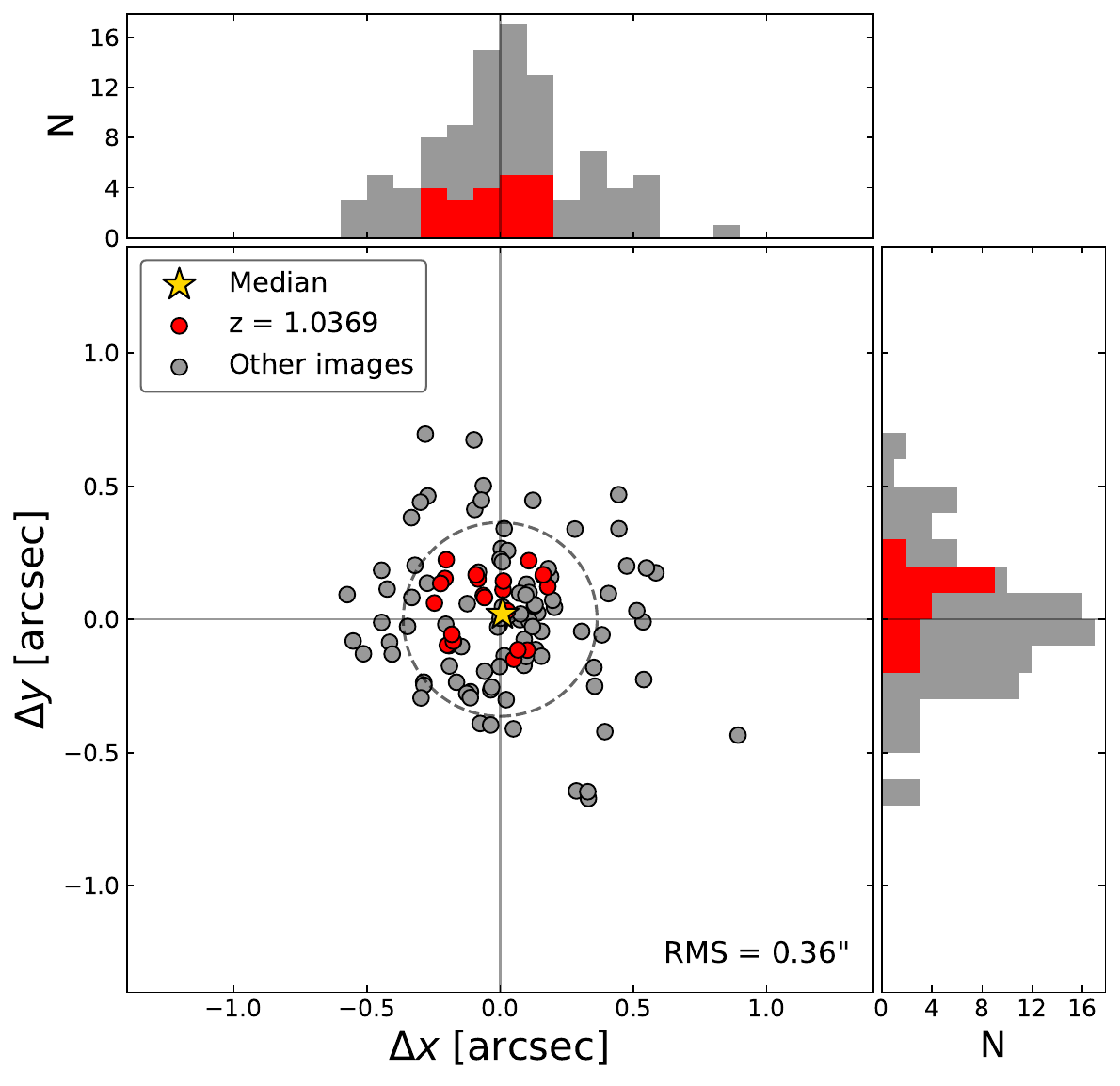}{\hsize}{8cm}
    \caption{Observed versus predicted displacements of the 115 multiple images, obtained with the point-like lens model. Histograms show the displacement distribution along each direction. Red circles correspond to the multiple images of the Snake ($z=1.0369$). The median displacement is shown with a yellow star, with a value of $(0.008'', 0.02'')$. The dashed black circle indicates the total rms value of $0.36''$.}
    \label{fig:plresiduals}
\end{figure}

We sampled the posterior of the point-like model with non-reversible parallel tempering~\citep{Syed2022, Surjanovic2022}, as implemented in \texttt{Pigeons.jl}~\citep{Surjanovic2023}. 
We ran the sampler with $65$ chains for $14$ rounds, doubling the number of iterations at each round, so that the final round consists of $2^{14}$ iterations, and yields $\gtrsim 1100$ tempered restarts. 
The point-like model reproduces the positions of the $N_{\mathrm{im}}=115$ multiple images with $\chipl=141$ for $126$ degrees of freedom, leading to a reduced chi-squared of $\tilde{\chi}^2_{\rm pl}=\chipl/{\rm d.o.f.}\simeq 1.1$ (see Table~\ref{tab:models}). 
The rms offset between observed and predicted positions of the multiple images is
\begin{equation}
    \Delta_\mathrm{rms}=
    \sqrt{
    \frac{1}{N_\mathrm{im}}
    \sum_{j=1}^{N_\mathrm{fam}}
    \sum_{i=1}^{N_{\mathrm{im}}^j}
    \left\|
    \vect{x}_{i,j}^\mathrm{obs}
    -
    \vect{x}_{i,j}^\mathrm{pred}(\boldsymbol{\xi},\vect{\beta}_j)
    \right\|^2
    } 
    =0.36''.
\end{equation}
The 21 images of the Snake knots have $\drms^{\rm Snake}=0.20\arcsec$. 
Figure~\ref{fig:offsets} shows the offsets of all images, and the marginalised posteriors are listed in Table~\ref{tab:posteriors}. 
In Fig.~\ref{fig:plresiduals} we show the separations, along the $x$ and $y$ directions, between the observed and model-predicted positions of the $115$ multiple images used to constrain the lens model. 
The figure shows that the model can accurately reproduce the observed position of the images, particularly those belonging to the Snake, highlighted in red.

Table~\ref{tab:models} compares this model with previous models of \mj{} from B19. 
C17, B18, and B19 reached $\drms=0.44''$, $0.45''$, and $0.46''$ on 82 images, respectively. 
Our model has a lower $\drms$ even though it fits $33$ more images, most of them in the region of the Snake, where the critical curves are shaped by the five perturbers. 
The comparison is not strictly like-for-like, for the following reasons. 
(i) The positional uncertainties that weight the fit differ from B19 (Sect.~\ref{sec:catalogue}). 
(ii) Most of the B19 multiple image positions have been re-measured on JWST data. 
(iii) There are 33 new multiple images used to constrain the mass model. 
(iv) Our mass model has ten more free parameters than that of~B19. 

The parameters of the point-like model are broadly consistent with those of B19 (their Table~3). 
The posterior of $\sigma_0^{\rm ref}$ ($315^{+13}_{-13}$\,km\,s$^{-1}$) is essentially the kinematic prior ($314\pm16$\,km\,s$^{-1}$), which shows that the multiple image positions add little information on the normalisation of the $\sigma$--$L$ relation once the kinematic calibration is imposed. 

Despite the large number of multiple images in their proximity, the five perturbers are only weakly constrained by the position of the point-like multiple images (see Table~\ref{tab:perturbers}). 
The posteriors of their velocity dispersions are indeed prior-dominated. 
Some of the truncation radii are essentially unconstrained within the prior range. 
For instance, $r_{\rm cut,4604}=0.4^{+1.5}_{-0.2}\,''$ is concentrated near the lower bound of the prior. 
This is the expected behaviour of the degeneracy between $\sigma_0$ and $r_{\rm cut}$ in Eq.~(\ref{eq:mR}). 
A few knot images at a given distance from a perturber constrain mainly its projected mass within that distance, not how the mass is distributed between the two mass parameters. 

The convergence of the chains was assessed with the potential scale reduction factor of~\citet{Gelman1992}. 
Its maximum value over the parameters is $\hat{R}_{\max}=1.0015<1.01$~\citep{Vehtari2021}. 
Sampling the point-like model took $\approx2$ days of wall-clock time on a $100$-core machine.

\begin{table*}
\caption{Summary of the SL models of MJ1206.}
\label{tab:models}
\centering
\begin{tabular}{lcccccccc}
\hline\hline\noalign{\smallskip}
Model & $N_{\rm im}$ & $N_{\rm pix}$ & $N_{\rm free}^{\rm lens}$ & $N_{\rm dof}$ & $\chipl$ & $\chiext$ & $\drms$ (\arcsec) & $\drms^{\rm Snake}$ (\arcsec)\\
\noalign{\smallskip}\hline\noalign{\smallskip}
B19 & 82 & -- & 22 & 88 & -- & -- & 0.46 & -- \\
Point-like (this work) & 115 & --      & 32 & 126          & 141 & --   & 0.36 & 0.20 \\
Extended (this work)   & 115 & 25\,434 & 33 & $\ge17\,459$ & 433 & 3389 & 0.63 & 0.10 \\
\noalign{\smallskip}\hline
\end{tabular}
\tablefoot{$N_{\rm free}^{\rm lens}$ is the number of free lens-model parameters (source positions and source pixels excluded); the extended model has, in addition, the regularisation parameter $\lambda$. $\chiext$ is computed with the rescaled noise map ($f=10$, Eq.~\ref{eq:f}), i.e.~it equals $w\,\chiext$ of Eq.~(\ref{eq:chitot}). The $\chi^2$ values of this work are not directly comparable with those of B19 because the positional uncertainties differ (Sect.~\ref{sec:catalogue}). The number of degrees of freedom of the extended model is a lower limit (Sect.~\ref{sec:extended}).}
\end{table*}


\section{Results II: adding the surface brightness of the Snake}
\label{sec:res_ext}

We sampled the posterior of Eq.~(\ref{eq:post}) with the affine-invariant ensemble sampler of~\citet{Goodman2010}, as implemented in \texttt{emcee}~\citep{ForemanMackey2013}, using $200$ walkers initialised from random draws of the point-like posterior. 
The extended-model sampling proceeded in two stages. 
In the first stage ($1.5\times10^4$ steps), the predicted images were not convolved with the PSF (i.e.~we adopted a Dirac-delta PSF), which reduces the cost of each likelihood evaluation. 
This stage acts as an extended burn-in that moves the walkers from the broad point-like posterior to the high-probability region of the extended model. 
In the second stage, we included the Gaussian PSF (Sect.~\ref{sec:jwst}) and continued the chain for $4\times10^3$ steps. 
All posterior statistics are computed from the second stage only. 
The mean acceptance fraction is $\approx14\%$. 
The (average) integrated autocorrelation time of the second stage is $\tau\simeq80$ steps, so the retained chain contains $\approx2500$ effectively independent samples. 
The full run took $\approx10$ days on a 100-core machine. 
Because the point-like and extended models have identical priors, starting the walkers from the point-like posterior does not bias the extended one and does not affect the stationary distribution of the chain, provided that the burn-in is discarded and the chain has reached stationarity~\citep[cf.~fundamental limit theorem for regular Markov chains, e.g.][]{Grinstead1997, Robert2013}; it only shortens the burn-in. 

\subsection{Reconstruction of the Snake}
\label{sec:snake_rec}

\begin{figure}
\centering
\figph{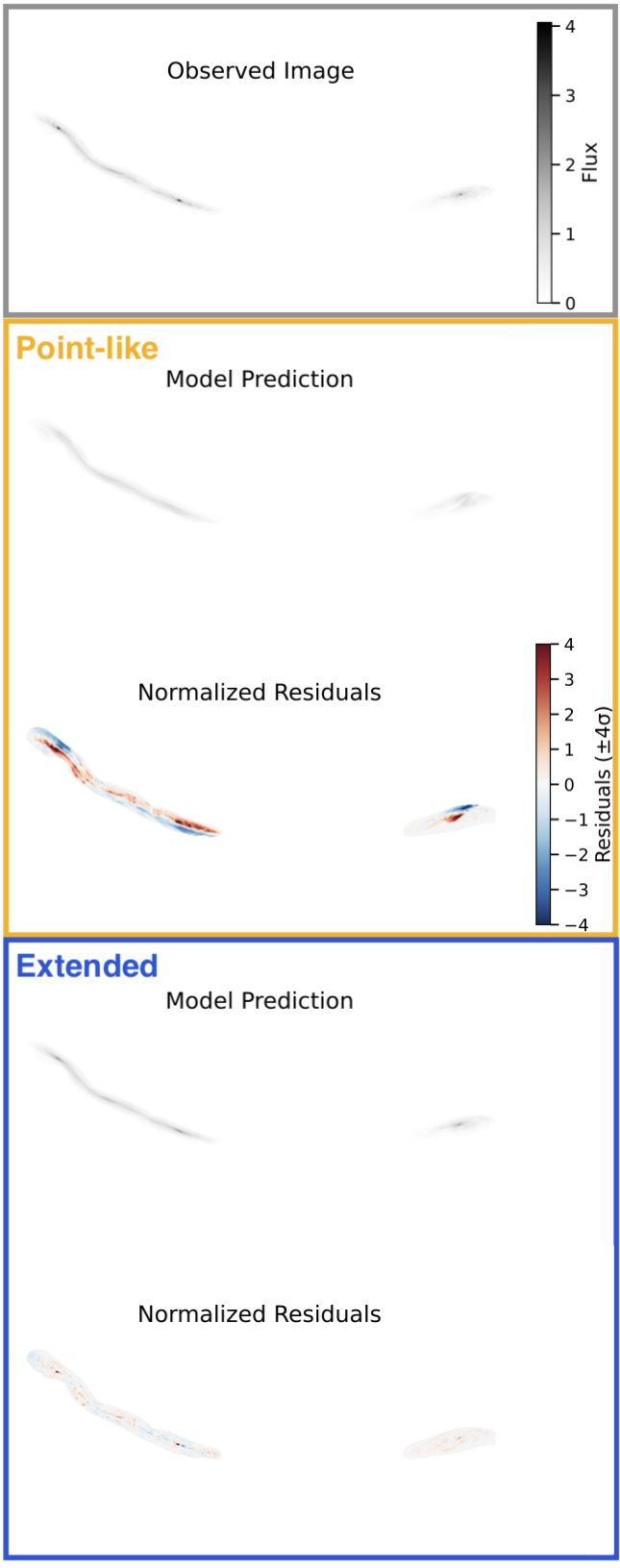}{0.45\textwidth}{12cm}
\caption{Surface-brightness reconstruction of the Snake and its counter-image in the JWST F150W2 band. \textit{Top row:} observed image in F150W2 within the masks. \textit{Yellow box:} model prediction, and normalised residuals (in units of the rescaled error map, clipped to the range $\pm4$) for the point-like model. \textit{Blue box:} same as the yellow box, but for the extended model. 
}
\label{fig:snakerec}
\end{figure}

\begin{figure}
    \centering
    \figph{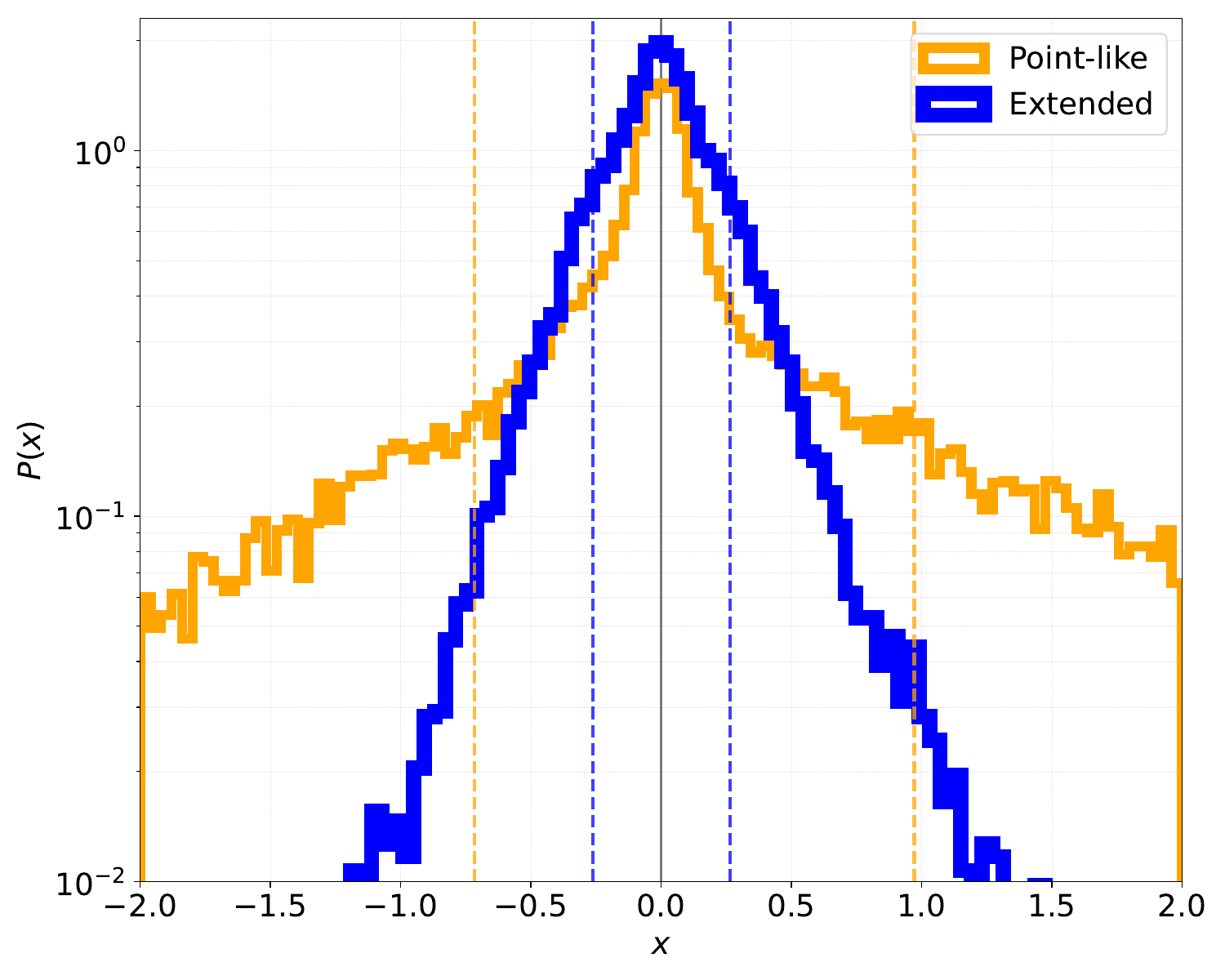}{\hsize}{6cm}
    \caption{Distribution of the normalised residuals, in units of the rescaled noise, of the $25\,434$ pixels within the masks for the point-like (orange) and extended (blue) models (cf.~Fig.~\ref{fig:snakerec}). Dashed lines mark the 68\% intervals: $[-0.72,0.97]$ and $[-0.26,0.26]$.}
    \label{fig:residhist}
\end{figure}

Figure~\ref{fig:snakerec} compares the observed F150W2 image of the Snake and its counter-image with the predictions of the two models. 
For the point-like model, the source was reconstructed a posteriori with the lens parameters fixed at the best-fit values, with a value of the regularisation parameter chosen to be equal to the best-fit value of the extended model.  
For the extended model, the source is reconstructed jointly with the lens parameters. 
In units of the rescaled noise ($f=10$), the normalised residuals $(d_i-d^{\rm pred}_i)/(f\,\sigma_i)$ of the point-like model have mean $0.098$ and standard deviation $1.164$, with a $68\%$ interval of $[-0.72,0.97]$; for the extended model the corresponding values are $0.012$, $0.365$, and $[-0.26,0.26]$ (see Fig.~\ref{fig:residhist}). 
Fitting the SB therefore reduces the scatter of the residuals by a factor of $3.2$. 
With the original error map, the pixel $\chi^2$ per pixel is $\chi^{2,\rm orig}_{\rm ext}/\Npix=3389\,f^2/\Npix\approx13.3$. 
The residuals are thus not consistent with the error map alone. 
The remaining structure reflects the approximate PSF, the finite resolution of the source grid, and deficiencies of the mass model (Sect.~\ref{sec:systematics}). 

\begin{figure}
    \centering
    \figph{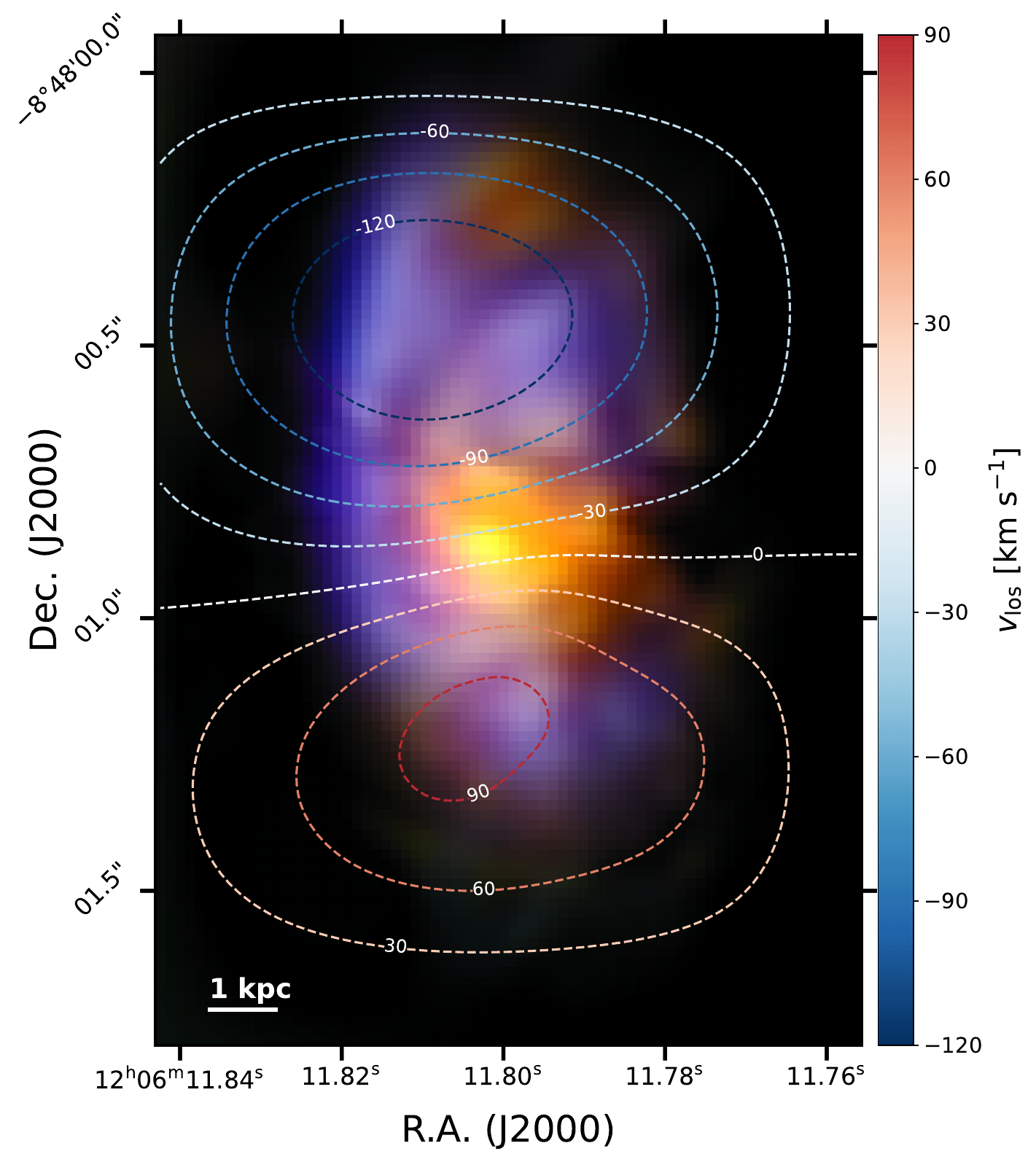}{\hsize}{12cm}
    \caption{Colour composite of the reconstructed source of the Snake and its counter-image ($z=1.0369$), obtained with the best-fit extended lens model (cf.~Fig.~\ref{fig:snakerec}). The stack of six HST/ACS bands (F435W, F475W, F606W, F625W, F775W, and F814W; rest frame $\approx0.2$--$0.4\,\mu$m) is shown in the blue channel, and the JWST F150W2 and F322W2 bands (rest frame $\approx0.5$--$1.2$ and $\approx1.2$--$2.0\,\mu$m) in the green and red channels, respectively. The bulge dominates in the near-infrared and is not detected in the rest-frame near-UV, which is dominated by star-forming clumps. Dashed lines are iso-velocity contours of the line-of-sight velocity field of the Snake (see Fig.~\ref{fig:velocitymap}), 
    traced back to the source plane; we did not account for the MUSE PSF. The velocity field has the resolution of the MUSE data, much coarser than that of the colour composite. 
    Coordinates are angular positions in the source plane.}
    \label{fig:source}
\end{figure}

The reconstructed source is a spiral galaxy with a compact central bulge and a clumpy disc, extending over $\approx 10$\,kpc. 
We then used the best-fit extended lens model to reconstruct the source also in the F322W2 band, and in a stack of the HST/ACS images, F435W, F475W, F606W, F625W, F775W, and F814W; we present the RGB of the reconstructed Snake source in~Fig.~\ref{fig:source}. 
At $z=1.0369$, the ACS stack samples the rest-frame near-UV ($\approx0.2$--$0.4$\,$\mu$m), where the reconstructed source is dominated by the star-forming clumps and the bulge is not visible. 
In F322W2 (rest frame $\approx1.2$--$2.0$\,$\mu$m) the bulge dominates. 
This colour structure agrees with the picture of an old central bulge surrounded by young, star-forming clumps~\citep[][]{Cava2018}. 

\begin{figure}
\centering
\figph{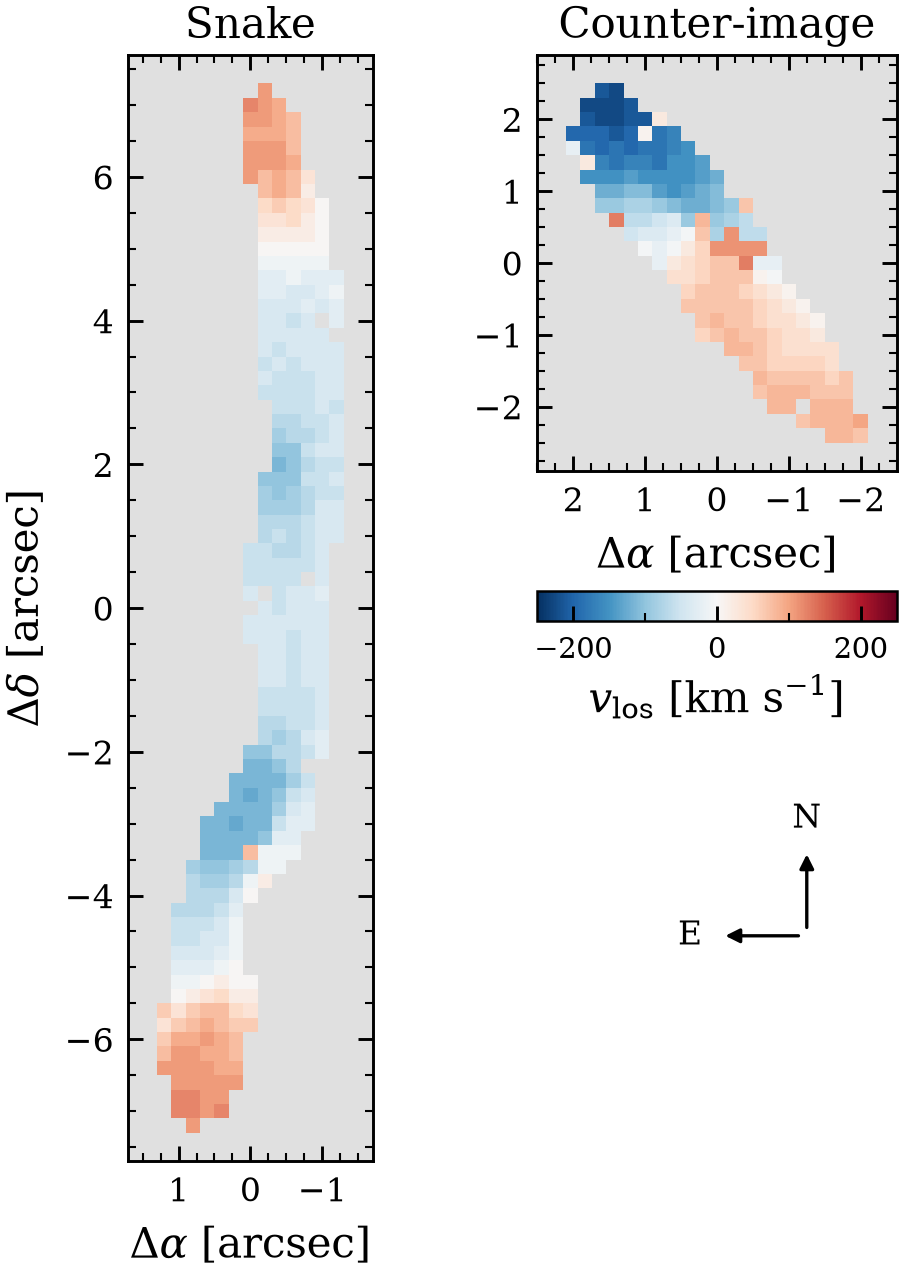}{0.45\textwidth}{12cm}
\caption{Line-of-sight velocity field of the Snake (left) and its counter-image (right) in the image plane, measured from the MUSE data-cube by cross-correlating the spectrum of each spaxel with an empirical template of the [\ion{O}{ii}]\,$\lambda\lambda3726,3729$ doublet with \texttt{xcross} (Angora et al., in prep.). Grey spaxels are masked. 
}
\label{fig:velocitymap}
\end{figure}

We also measured the line-of-sight velocity field of the Snake and its counter-image from the MUSE data-cube with \texttt{xcross} (Angora et al., in prep.), by cross-correlating the spectrum of each spaxel with an empirical template of the [\ion{O}{ii}]\,$\lambda\lambda3726,3729$ doublet, weighting each wavelength channel by the inverse of the MUSE variance. 
The measured velocity maps are shown in Fig.~\ref{fig:velocitymap}. 
We then mapped these velocity fields to the source plane with the best-fit extended model (Sect.~\ref{sec:extended}), and show them as iso-velocity contours on top of the reconstructed RGB source in Fig.~\ref{fig:source}. 


\subsection{Statistical precision of the mass model}
\label{sec:precision}

\begin{figure*}
\centering
\figph{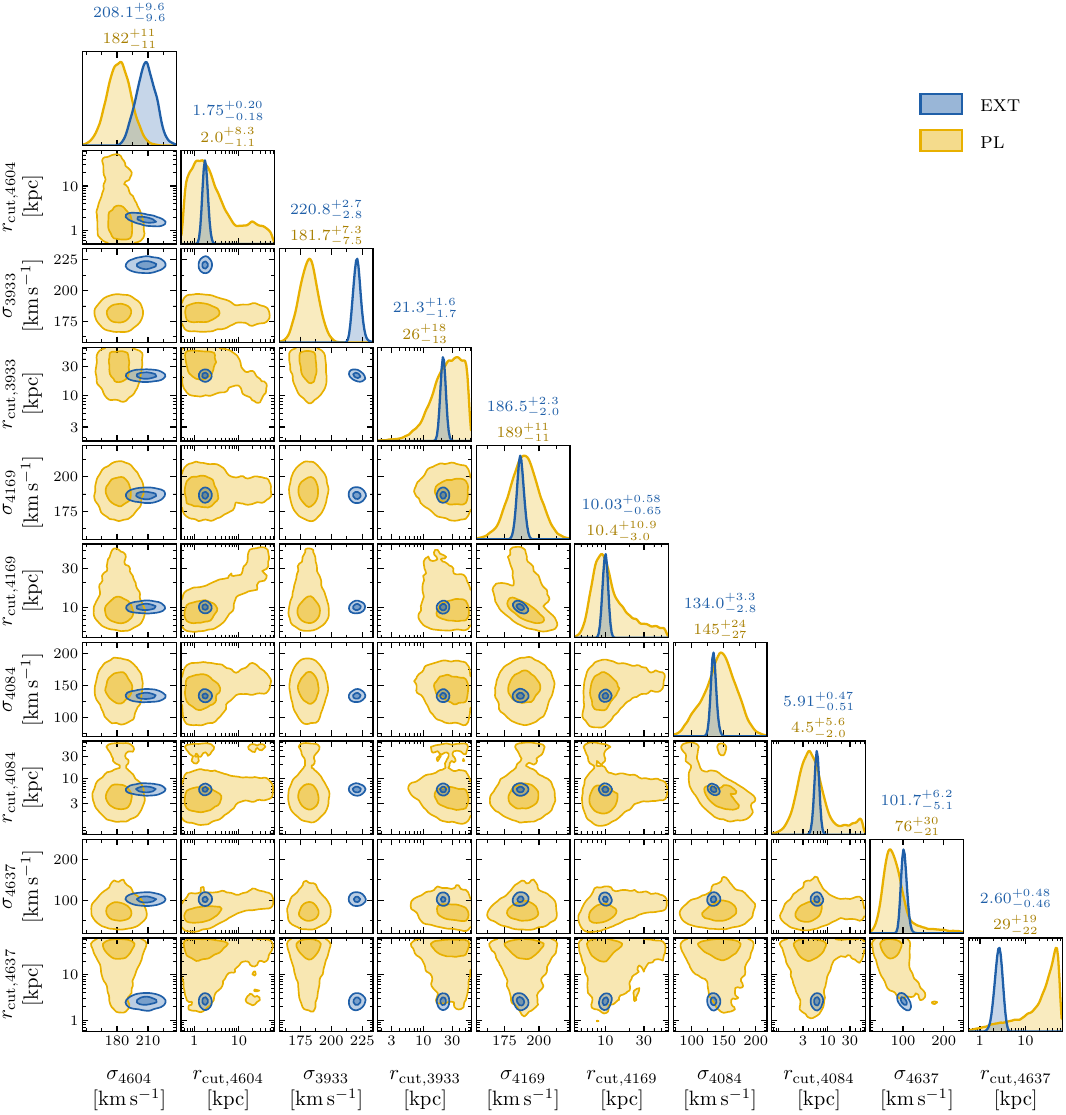}{0.9\textwidth}{12cm}
\caption{Marginalised one- and two-dimensional posteriors of the subset of the parameters of the five perturbers, for the point-like (orange) and extended (blue) models. The full corner plot is shown in Fig.~\ref{fig:cornerfull}.}
\label{fig:corner}
\end{figure*}

\begin{figure}
\centering
\figph{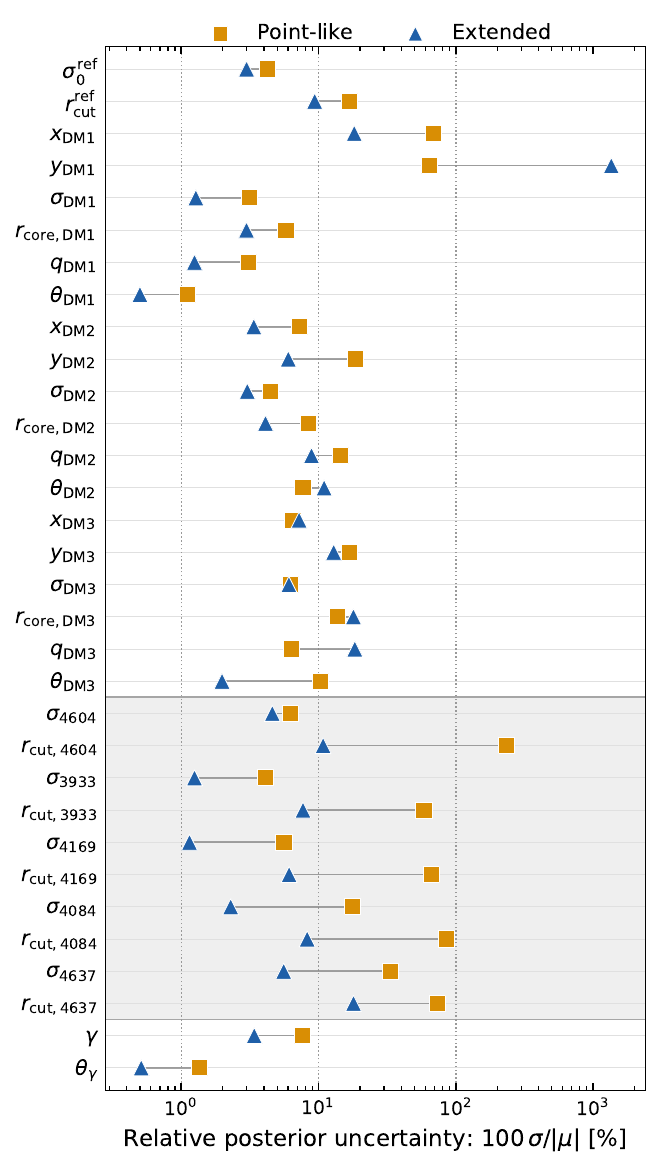}{\hsize}{12cm}
\caption{Relative 68\% uncertainties, $\sigma/|\mu|$, of the 32 (common) free parameters in the point-like (orange squares) and extended (blue triangles) models. The shaded rows show the ten parameters of the five perturbers adjacent to the Snake. The values for positions and angles depend on the adopted zero points (Sect.~\ref{sec:precision}).}
\label{fig:relerr}
\end{figure}

Figure~\ref{fig:corner} compares the marginalised posteriors of the two models, while Fig.~\ref{fig:relerr} and Table~\ref{tab:posteriors} quantify the change for each parameter. We define $\sigma$ as the half-width of the 68\% credible interval. 
Including the SB reduces the statistical uncertainty for 29 of the 32 model parameters, with a median ratio of $\sigma_{\rm ext}/\sigma_{\rm pl}=0.46$. 
The gain depends strongly on the distance of the mass component from the arc.
For the cluster-scale halos DM2 and DM1, at $\approx13''$ and $\approx21''$ from the centroid of the Snake knots, the median ratios are $0.51$ and $0.49$, respectively, whereas for the distant halo DM3 ($\approx50''$) the median ratio is $\approx 1$, i.e.~no overall gain.

For the five perturbers, the median ratio of $\sigma_{\rm ext}/\sigma_{\rm pl}$ is $0.13$. 
The velocity-dispersion uncertainties decrease by factors of 1.2, 2.7, 5.0, 8.3, and 4.5 for members with IDs 4604, 3933, 4169, 4084, and 4637, respectively. 
The truncation radii go from almost prior-limited to measured with 8--18\% precision, with ratios $\sigma_{\rm ext}/\sigma_{\rm pl}=0.02$--$0.13$. 

Figure~\ref{fig:relerr} shows the relative uncertainties, $\sigma/|\mu|$. 
Relative uncertainties depend on the zero point of positions and angles, and they are not meaningful for the coordinates of DM1, which are close to the origin of the coordinate system. 
The ratios $\sigma_{\rm ext}/\sigma_{\rm pl}$ in Table~\ref{tab:posteriors} instead are free of this problem. 

The overall gain is smaller than the one to two orders of magnitude found by~\citet{Schuldt2026a} for all the parameters of MACS\,J1149.5$+$2223. 
It is comparable only for the perturbers, and for them the point-like uncertainty is set by the prior. 
The two analyses differ in the number of pixels ($25\,434$ versus $\sim77\,000$), in the position of the arcs with respect to the cluster-scale halos, and in the weighting of the pixel term. 

\begingroup
\setlength{\tabcolsep}{3.4pt}  
\renewcommand{\arraystretch}{1.15}
\begin{table}[h!] 
\caption{Free parameters of the mass model, adopted priors, and marginalised posteriors of the point-like and extended models.}
\label{tab:posteriors}
\centering
\small
\begin{tabular}{llllll}
\hline\hline\noalign{\smallskip}
Parameter & Unit & Prior & Point-like & Extended & $\sigma_{\rm ext}/\sigma_{\rm pl}$ \\
\noalign{\smallskip}\hline\noalign{\smallskip}
\multicolumn{6}{l}{\textbf{Cluster members (253; circular dPIE)}} \\
$\sigma_{0}^{\rm ref}$  & km\,s$^{-1}$ & $\mathcal{N}(314,16)$    & $315^{+13}_{-13}$       & $337^{+10}_{-10}$       & 0.75 \\
$r_{\rm cut}^{\rm ref}$ & arcsec       & $\mathcal{U}[1,10]$      & $4.7^{+0.9}_{-0.7}$     & $5.4^{+0.5}_{-0.5}$     & 0.6 \\
\multicolumn{6}{l}{\textbf{Cluster-scale halo DM1 (PIEMD)}} \\
$x_{\rm DM1}$        & arcsec       & $\mathcal{U}[-3,3]$         & $-0.5^{+0.3}_{-0.3}$    & $-0.87^{+0.17}_{-0.15}$ & 0.50 \\
$y_{\rm DM1}$        & arcsec       & $\mathcal{U}[-3,3]$         & $0.28^{+0.18}_{-0.18}$  & $-0.01^{+0.13}_{-0.11}$ & 0.67 \\
$\sigma_{0,\rm DM1}$ & km\,s$^{-1}$ & $\mathcal{U}[450,1200]$     & $966^{+28}_{-32}$       & $1043^{+14}_{-13}$      & 0.44 \\
$r_{\rm core,DM1}$   & arcsec       & $\mathcal{U}[0.1,20]$       & $6.3^{+0.4}_{-0.4}$     & $7.5^{+0.2}_{-0.4}$     & 0.61 \\
$q_{\rm DM1}$        & --           & $\mathcal{U}[0.1,1]$        & $0.45^{+0.01}_{-0.01}$  & $0.48^{+0.01}_{-0.01}$  & 0.43 \\
$\theta_{\rm DM1}$   & rad          & $\mathcal{U}[-\pi/2,\pi/2]$ & $1.21^{+0.01}_{-0.01}$  & $1.27^{+0.01}_{-0.01}$  & 0.47 \\
\multicolumn{6}{l}{\textbf{Cluster-scale halo DM2 (PIEMD)}} \\
$x_{\rm DM2}$        & arcsec       & $\mathcal{U}[0,30]$         & $9.5^{+0.7}_{-0.7}$     & $7.0^{+0.2}_{-0.2}$     & 0.34 \\
$y_{\rm DM2}$        & arcsec       & $\mathcal{U}[-5,25]$        & $5.2^{+1.0}_{-1.0}$     & $8.9^{+0.6}_{-0.5}$     & 0.56 \\
$\sigma_{0,\rm DM2}$ & km\,s$^{-1}$ & $\mathcal{U}[10,1200]$      & $655^{+30}_{-28}$       & $609^{+17}_{-20}$       & 0.63 \\
$r_{\rm core,DM2}$   & arcsec       & $\mathcal{U}[0.1,40]$       & $12.7^{+1.1}_{-1.0}$    & $11.5^{+0.5}_{-0.5}$    & 0.45 \\
$q_{\rm DM2}$        & --           & $\mathcal{U}[0.1,1]$        & $0.41^{+0.06}_{-0.06}$  & $0.40^{+0.03}_{-0.04}$  & 0.59 \\
$\theta_{\rm DM2}$   & rad          & $\mathcal{U}[-\pi/2,\pi/2]$ & $-0.41^{+0.03}_{-0.03}$ & $-0.13^{+0.01}_{-0.01}$   & 0.45 \\
\multicolumn{6}{l}{\textbf{Cluster-scale halo DM3 (PIEMD)}} \\
$x_{\rm DM3}$        & arcsec       & $\mathcal{U}[-60,-5]$       & $-29.9^{+1.7}_{-2.1}$   & $-32.3^{+2.4}_{-2.3}$   & 1.2  \\
$y_{\rm DM3}$        & arcsec       & $\mathcal{U}[-60,60]$       & $-5.5^{+1.0}_{-0.9}$    & $-11.1^{+1.4}_{-1.5}$   & 1.6  \\
$\sigma_{0,\rm DM3}$ & km\,s$^{-1}$ & $\mathcal{U}[10,1100]$      & $604^{+40}_{-35}$       & $436^{+27}_{-26}$       & 0.70 \\
$r_{\rm core,DM3}$   & arcsec       & $\mathcal{U}[0.1,40]$       & $13.7^{+2.0}_{-1.8}$    & $9.6^{+1.9}_{-1.6}$     & 0.91  \\
$q_{\rm DM3}$        & --           & $\mathcal{U}[0.1,1]$        & $0.74^{+0.05}_{-0.05}$  & $0.53^{+0.10}_{-0.09}$  & 2.1  \\
$\theta_{\rm DM3}$   & rad          & $\mathcal{U}[0,\pi]$        & $2.0^{+0.2}_{-0.2}$     & $2.91^{+0.06}_{-0.06}$   & 0.28 \\
\multicolumn{6}{l}{\textbf{Snake perturbers (circular dPIE)}} \\
$\sigma_{0,4604}$    & km\,s$^{-1}$ & $\mathcal{N}(184.9,11.4)$   & $182^{+11}_{-12}$       & $208^{+10}_{-10}$       & 0.84 \\
$r_{\rm cut,4604}$   & arcsec       & $\mathcal{U}[0.1,10]$       & $0.4^{+1.5}_{-0.2}$     & $0.31^{+0.04}_{-0.03}$  & 0.04 \\
$\sigma_{0,3933}$    & km\,s$^{-1}$ & $\mathcal{N}(182.0,7.7)$    & $182^{+7}_{-7}$         & $221^{+3}_{-3}$         & 0.37 \\
$r_{\rm cut,3933}$   & arcsec       & $\mathcal{U}[0.1,10]$       & $4.6^{+3.2}_{-2.2}$     & $3.8^{+0.3}_{-0.3}$     & 0.11 \\
$\sigma_{0,4169}$    & km\,s$^{-1}$ & $\mathcal{N}(194.0,10.1)$   & $189^{+11}_{-11}$       & $187^{+2}_{-2}$         & 0.20 \\
$r_{\rm cut,4169}$   & arcsec       & $\mathcal{U}[0.1,10]$       & $1.8^{+1.9}_{-0.5}$     & $1.8^{+0.1}_{-0.1}$     & 0.09 \\
$\sigma_{0,4084}$    & km\,s$^{-1}$ & $\mathcal{N}(147.3,23.4)$   & $145^{+24}_{-27}$       & $134^{+3}_{-3}$         & 0.12 \\
$r_{\rm cut,4084}$   & arcsec       & $\mathcal{U}[0.1,10]$       & $0.8^{+1.0}_{-0.4}$     & $1.04^{+0.08}_{-0.09}$  & 0.13 \\
$\sigma_{0,4637}$    & km\,s$^{-1}$ & $\mathcal{U}[20,250]$       & $76^{+30}_{-21}$        & $102^{+6}_{-5}$         & 0.22 \\
$r_{\rm cut,4637}$   & arcsec       & $\mathcal{U}[0.1,10]$       & $5.0^{+3.5}_{-3.9}$     & $0.46^{+0.08}_{-0.08}$  & 0.02 \\
\multicolumn{6}{l}{\textbf{External shear}} \\
$\gamma$             & --           & $\mathcal{U}[0,1]$          & $0.12^{+0.01}_{-0.01}$  & $0.16^{+0.01}_{-0.01}$ & 0.60 \\
$\theta_{\gamma}$    & rad          & $\mathcal{U}[0,\pi]$        & $1.72^{+0.02}_{-0.02}$  & $1.60^{+0.01}_{-0.01}$  & 0.35 \\
\multicolumn{6}{l}{\textbf{Regularisation}} \\
$\lambda$            & --           & $\mathcal{U}[0,1000]$       & --                      & $77^{+9}_{-7}$      & -- \\
\noalign{\smallskip}\hline
\end{tabular}
\tablefoot{Medians with 16th--84th percentile uncertainties. $\sigma_{\rm ext}/\sigma_{\rm pl}$ is the ratio of the half-widths of the 68\% credible intervals of the extended and point-like posteriors. Positions $(x,y)$ are offsets from the BCG (B19). Angles follow the \gravity{} convention. $\mathcal{N}(\mu,\sigma)$: Gaussian prior; $\mathcal{U}[a,b]$: flat prior. The Gaussian widths of the perturber priors are four times the measurement uncertainties of the MUSE velocity dispersions. The slopes of the $\sigma_0$--$L$ and $r_{\rm cut}$--$L$ relations are fixed to $\alpha=0.29$ and $\beta_{\rm cut}=0.62$, respectively. The external shear strength from the model posterior is large, but it is consistent with previous studies~\citep[][B19]{Eichner2013}. The shear mainly describes the environment of the cluster, but it is partly degenerate with the ellipticities and orientations of the cluster-scale halos~\citep{Eichner2013}. The extended model has, in addition, the regularisation constant $\lambda$.}
\end{table} 
\endgroup

\subsection{Accuracy: tension between the two sets of constraints}
\label{sec:accuracy}

The gain in precision comes with a change in the solution. 
In the extended model the image-position term increases from $\chipl=141$ to $433$, and $\drms$ over all 115 images increases from $0.36''$ to $0.63''$; over the Snake knots, instead, it decreases from $0.20''$ to $0.10''$ (Table~\ref{tab:models}). 
Despite the rescaling of the noise, the pixel term dominates the total $\chi^2$ at the best fit ($w\chiext=3389$ versus $\chipl=433$). 

Several parameters move well outside the point-like posterior (Table~\ref{tab:posteriors}). 
Measured in units of the point-like uncertainty, $|\mu_{\rm ext}-\mu_{\rm pl}|/\sigma_{\rm pl}$, $16$ of the $32$ medians shift by at least $2\sigma_{\rm pl}$, and twelve by more than $3\sigma_{\rm pl}$. 
The extended posterior is therefore not contained within the point-like one: the pixels pull the model into a region of parameter space that the other multiple images disfavour, as the increase of $\chipl$ shows.

The most notable single shift concerns member 3933. 
The extended model requires $\sigma_0=221\pm3$\,km\,s$^{-1}$, whereas the kinematic prior is $182.0\pm7.7$\,km\,s$^{-1}$. 
The difference is $\approx 5$ times the prior width, that is, about $20$ times the statistical uncertainty of the measurement, which does not include systematic errors in the kinematic analysis.
The measured value of 3933 (i.e.~the one defining the kinematic prior) lies, however, $\approx40$\,km\,s$^{-1}$ (i.e.\ $\approx1.3$ times the intrinsic scatter) below the value predicted by the $\sigma_0$--$L$ relation for its magnitude ($\approx224$\,km\,s$^{-1}$; Fig.~\ref{fig:scalingrel}), while the extended-model value is close to this prediction. 
At the same time, the truncation radius of this member decreases from the poorly constrained $4.6^{+3.2}_{-2.2}\,\arcsec$ to $3.8\pm0.3''$ ($21.5$ kpc). 
The shift in the $\sigma_0$ of member 3933 ($\approx40$\,km\,s$^{-1}$) is consistent with the systematic offset found by~\citet{Bianchetti2026} between the velocity dispersions measured within apertures and the dPIE $\sigma_0$ inferred from dynamical models. 
By fitting the spatially resolved MUSE velocity-dispersion profiles of cluster members in Abell\,2744 and MACS\,J0416.1$-$2403 with dynamical models that account for the PSF and for the averaging within the apertures, they obtained values of $\sigma_0$ systematically higher than the aperture measurements, with normalisations of the $\sigma_0$--$L$ relation higher by $\approx50$\,km\,s$^{-1}$. 
A dynamical model of the resolved kinematics of member 3933 would test this interpretation directly. 
Members 4169 and 4084 remain within one prior width of their measured velocity dispersions, while member 4604 lies $\approx2$ prior widths above its measurement. 
With $M_{\rm tot}=\pi\sigma_0^2r_{\rm cut}/G$, the median total masses of the five perturbers in the extended model range from $1.9\times10^{10}\,M_\odot$ (4637) to $7.5\times10^{11}\,M_\odot$ (3933; see also Fig.~\ref{fig:men20}). 

\subsection{Compactness of the Snake perturbers}
\label{sec:compactness}

\begin{figure}
    \centering
    \figph{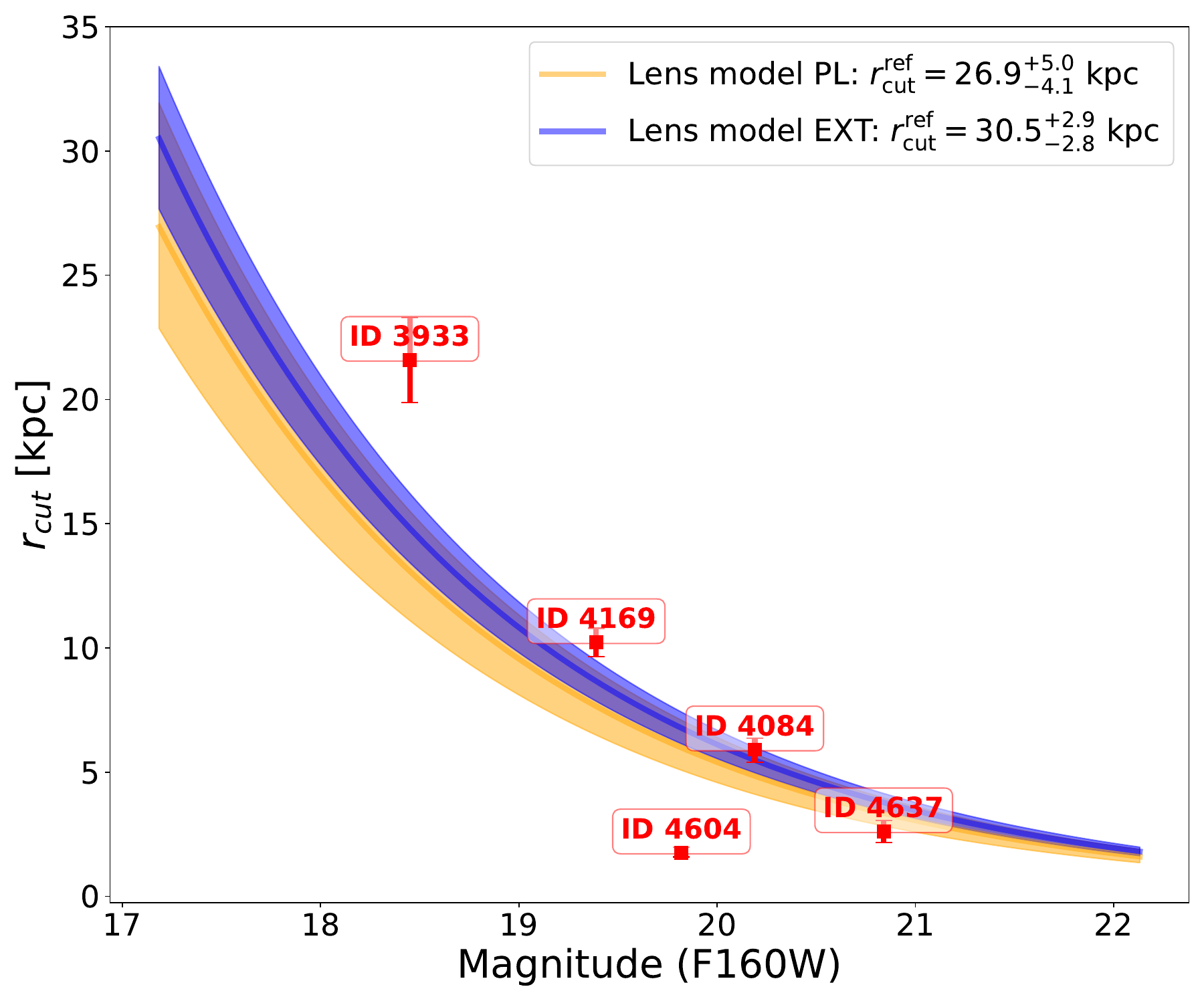}{\hsize}{8cm}
    \caption{Truncation radius as a function of HST F160W magnitude for the cluster members. The orange and blue lines and shaded regions show the median $r_{\rm cut}$--F160W relation, and its $68\%$ credible interval, of the point-like and extended models, respectively, as given by Eq.~(\ref{eq:scaling}) with $\beta_{\rm cut}=0.62$. The red squares show the median truncation radii, with $68\%$ credible intervals, of the five Snake perturbers obtained from the posteriors of the extended model.}
    \label{fig:scalingrel_rcut}
\end{figure}

Figure~\ref{fig:scalingrel_rcut} compares the truncation radii of the five perturbers with the $r_{\rm cut}$--$L$ relation of the other cluster members. 
The two models give consistent normalisations, $r_{\rm cut}^{\rm ref}=26.9^{+5.0}_{-4.1}$\,kpc (point-like) and $30.5^{+2.9}_{-2.8}$\,kpc (extended), and the SB constraints reduce the uncertainty by $\approx40\%$. 
The truncation radii of the perturbers are poorly constrained in the point-like model (Table~\ref{tab:perturbers}), so only the extended model allows a galaxy-by-galaxy comparison with the relation. 
At the extended-model normalisation, members 4084 and 4169 lie within $\approx20\%$ of the relation, and 4637 lies $\approx30\%$ below it. 
Member 3933 is $\approx1.5$ times more extended than predicted for its magnitude ($21.5$ versus $\approx15$\,kpc), whereas member 4604 is about four times more truncated ($1.8$ versus $\approx7$\,kpc). 
A relation with fixed slope and no intrinsic scatter cannot reproduce this spread, which supports modelling these galaxies individually (Sect.~\ref{sec:perturbers}). 

These galaxies were studied by~\citet{Eichner2013}, who fitted the HST SB of the Snake and of its counter-image with the cluster-scale mass fixed, repeating the fit for 30 cluster models drawn from their position-based posterior, and using truncated isothermal profiles identical to Eq.~(\ref{eq:dpie}).
For G1, G2, G4, and G5 (our 4604, 3933, 4169, and 4084), which they constrained to follow a common truncation law, they found truncation radii between $20$ and $30$\,kpc (their Table~6), with G2 (3933) the most extended, as in our model.
Our truncation radii for the other three galaxies are smaller ($2$--$10$\,kpc, versus $20$--$24$\,kpc), while our velocity dispersions are larger for all four ($134$--$221$\,km\,s$^{-1}$, versus $124$--$165$\,km\,s$^{-1}$), a combination that runs along the $\sigma_0$--$r_{\rm cut}$ degeneracy of Eq.~(\ref{eq:mR}). 

Several differences between the two analyses can contribute to these discrepancies. 
(i) The velocity dispersions of~\citet{Eichner2013} were not constrained by internal kinematics, and they lie $\approx10$--$30\%$ below the MUSE measurements, whereas ours are anchored to them by the priors. At fixed enclosed mass, a larger $\sigma_0$ requires a smaller $r_{\rm cut}$. 
(ii) Their truncation radii are not independent: the common scaling law imposes $r_{\rm t}\propto\sigma^{4/3}$ (their Eq.~14), so their spread among G1, G2, G4, and G5 only reflects the spread in $\sigma$. 
(iii) \citet{Eichner2013} kept the cluster-scale mass fixed to elliptical NFW models constrained by a largely photometric set of multiple images, whereas our cluster-scale halos are optimised jointly with the SB, constrained by a larger set of spectroscopic multiple images coming from MUSE data. 
(iv) The mass parametrisations and the constraints differ. \citet{Eichner2013} described the cluster with a single elliptical NFW halo, an external shear, and 92 member galaxies following scaling relations (ten lens parameters), constrained by 52 multiple images of 16 sources, nine of which had free redshifts. Our model includes three cored isothermal halos, three fixed hot-gas components, an external shear, 253 members on kinematically calibrated scaling relations, and the five individually optimised perturbers (32 lens parameters), and it is constrained by 115 multiple images of 28 sources, all with spectroscopic redshifts (Sects.~\ref{sec:massmodel} and~\ref{sec:catalogue}). 
(v) Their G1--G5 subhalos are elliptical with free orientation, whereas ours are circular. Since the arc samples each member over a limited range of azimuths, the assumed ellipticity affects the inferred $\sigma_0$ and $r_{\rm cut}$. 
(vi) \citet{Eichner2013} subtracted the light of G1--G5 from the HST images, whereas we did not model the light of the members in the F150W2 image, where they are brighter relative to the arc (Sect.~\ref{sec:systematics}). 
The differences between the two analyses are several times larger than the statistical uncertainties of either. They are a direct example of the conclusion of Sect.~\ref{sec:systematics}: once the SB of an arc is used, the parameters of individual members are limited by the modelling assumptions, not by the statistical uncertainties.

The truncation radii constrained by the SB of the Snake allow us to place these cluster members in the plane of maximum circular velocity versus subhalo mass, which \citet{Meneghetti2020} used to show that cluster substructures inferred from lens models are more compact than subhalos in simulated clusters. 
For a dPIE with vanishing core radius, the three-dimensional mass profile is $M(r)=(2\sigma_0^2 r_{\rm cut}/G)\arctan(r/r_{\rm cut})$~\citep{Eliasdottir2007}. 
The circular velocity $V(r)=[GM(r)/r]^{1/2}$ therefore decreases monotonically with $r$, and its maximum, reached for $r\ll r_{\rm cut}$, is $V_{\rm circ}=\sqrt{2}\,\sigma_0$. 
The total mass, in the vanishing core radius approximation, is $M_{\rm sub}=\pi\sigma_0^2 r_{\rm cut}/G$ (cf.~Eq.~\ref{eq:mR}). 
At fixed mass, a higher $V_{\rm circ}$ therefore corresponds to a smaller truncation radius, i.e.\ a more compact subhalo.

\begin{figure}
    \centering
    \figph{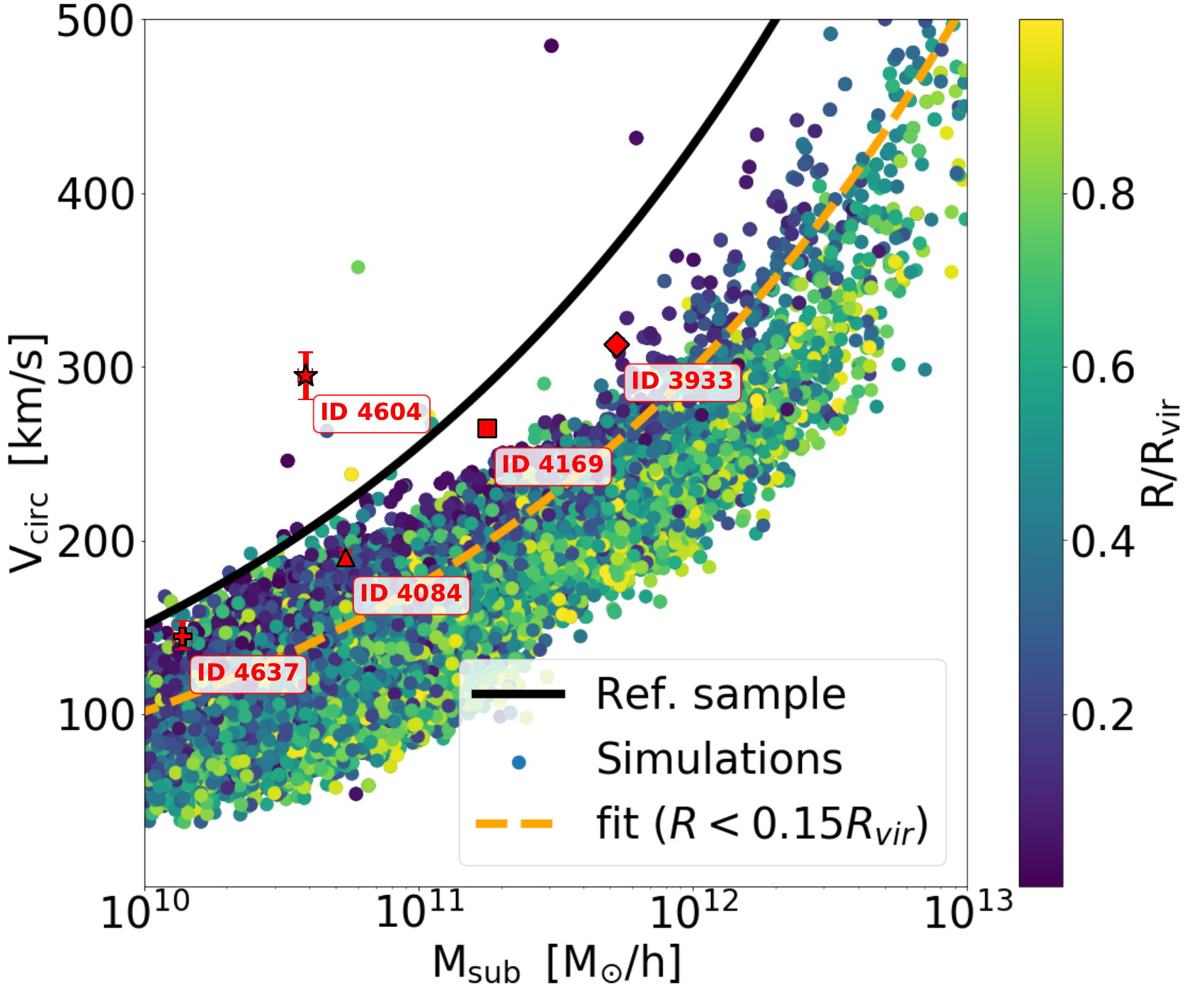}{\hsize}{8cm}
    \caption{Maximum circular velocity versus total mass for the five cluster members optimised outside the scaling relations in the extended model (red symbols, labelled with their IDs), overplotted on Fig.~4A of~\citet{Meneghetti2020}. Coloured circles are simulated subhalos, colour-coded by their distance from the cluster centre in units of the virial radius. The orange dashed line is the best-fit relation for simulated subhalos within $0.15\,R_{\rm vir}$, and the black line is the average relation of the observational reference sample. For the five perturbers, $V_{\rm circ}=\sqrt{2}\,\sigma_0$ and $M_{\rm sub}=\pi\sigma_0^2r_{\rm cut}/G$, expressed in units of $M_\odot h^{-1}$, with $h=0.7$. Error bars are 68\% statistical uncertainties.
    }
    \label{fig:men20}
\end{figure}

Figure~\ref{fig:men20} compares the five perturbers of the extended model with Fig.~4A of \citet{Meneghetti2020}. 
That figure shows the average relation of their observational reference sample, derived from the lens models of \mj{}, MACS\,J0416.1$-$2403, and Abell\,S1063 with kinematic priors on the subhalo scaling relations (B19), together with the simulated subhalos and the best-fit relation for those within $0.15\,R_{\rm vir}$ of the cluster centre, $R_{\rm vir}$ being the cluster virial radius. 
The perturbers lie at projected distances of $\approx18$--$22\arcsec$ ($\approx$100--130\,kpc) from the BCG, i.e.\ at $R\lesssim 0.05\,R_{\rm vir}$ \citep[$R_{\rm vir} \simeq 2.5$\,Mpc;][]{Umetsu2014}, well within the region to which the simulated relation applies. 
Four of them (3933, 4169, 4084, and 4637) lie between the two relations, in the upper part of the simulated distribution. 
They are therefore less compact than the average reference-sample galaxy of the same mass, but more compact than typical simulated subhalos. 
Member 4604 is the exception: with $V_{\rm circ}\approx294$\,km\,s$^{-1}$ at $M_{\rm sub}\approx3.9\times10^{10}\,M_\odot h^{-1}$, it lies well above both relations, in a region occupied by only a handful of simulated subhalos. 

These results come with several caveats. 
First, $M_{\rm sub}$ depends on the adopted profile (circular dPIE with $r_{\rm core}=0$) and on $r_{\rm cut}$, which is the parameter most affected by the tensions discussed in Sect.~\ref{sec:tension}; this applies in particular to member 3933, whose $\sigma_0$ exceeds its kinematic prior. 
Second, the uncertainties are statistical only. 
With five galaxies, these results neither confirm nor rule out the excess of galaxy--galaxy strong-lensing events reported by \citet{Meneghetti2020}. 
They show, however, that pixel-level SB constraints can measure the compactness of individual cluster members, which has so far been inferred statistically through scaling relations, and has only recently started to be measured for individual members with dynamical models of their resolved stellar kinematics~\citep{Bianchetti2026}. 
Applying this approach to the members adjacent to other extended arcs would provide a galaxy-by-galaxy test of the subhalo compactness implied by that result.

\section{Discussion}
\label{sec:discussion}

\subsection{Why does surface brightness constrain the mass model?}
\label{sec:why}

The positions of a family of point-like multiple images constrain the differences between the deflection angles, that is, between the first derivatives of the lensing potential, at the image positions, because the source position is unknown. 
The SB of an extended image carries complementary information. Matching the same source to several images pixel by pixel indeed constrains the local Jacobian of the lens mapping, $\mat{A}=\partial\vect{\beta}/\partial\vect{x}$, and thus the second derivatives of the potential (convergence and shear) along the arc. 
It also constrains the relative magnifications and the local orientation and position of the critical curve over the full length of the arc. 
For the Snake, this information is available over a $\approx 12.6''$-long strip, rather than at just the positions of the knots within the arc. 

This explains why the perturbers gain the most. 
Equation~(\ref{eq:mR}) shows that the projected mass enclosed within a distance $R$ from a dPIE depends on $\sigma_0$ and $r_{\rm cut}$ in different combinations at different $R$: for $R\ll r_{\rm cut}$ it depends only on $\sigma_0$ ($M\propto\sigma_0^2R$), and for $R\gg r_{\rm cut}$ only on the total mass ($M\propto\sigma_0^2r_{\rm cut}$). 
The closest knot images lie $0.5''$--$2.9''$ from the five perturbers, comparable to their truncation radii in the extended model ($\approx0.3''$--$3.8''$), and the arc extends to several arcseconds beyond them (Sect.~\ref{sec:snake}). 
The arc pixels therefore sample the deflection field of each member over a range of radii, on both sides of $r_{\rm cut}$, and of azimuths.
This helps in breaking the $\sigma_0$--$r_{\rm cut}$ degeneracy that a few knot images cannot break (Sect.~\ref{sec:res_pl}). 
The cluster-scale halos affect the arc mainly through the gradient of their deflection field across it, and benefit to a lesser degree; the contribution of the distant halo DM3 to the Jacobian along the arc is nearly uniform and can be partly absorbed by the external shear and by the other halos.

\subsection{Tension between the constraints and model flexibility}
\label{sec:tension}

The main caveat of our results is that the more precise extended solution fits the positions of the other multiple images worse (Sect.~\ref{sec:accuracy}). 
The same behaviour appears in both previous cluster-scale SB analyses. 
In~\citet{Acebron2024}, $\drms$ increased from $0.15''$ to $0.63''$ when the pixels of the quasar host were added without re-weighting. 
\citet{Schuldt2026a} found that $\drms$ increased from $0.39''$ to $0.73''$ when the pixel term dominated the likelihood, and to $0.44''$ only when the two terms had similar values at the best fit. 
Our weighting was designed to balance the expected values of the two terms (Sect.~\ref{sec:extended}). 
Because the SB residuals exceed the noise ($\chi^{2,\rm orig}_{\rm ext}/\Npix\approx13.3$), however, the pixel term still dominates the total $\chi^2$ by a factor of $\approx 7.8$. 
Our result ($\drms=0.63''$) is therefore closer to the pixel-dominated regime than intended. 
Equalising the achieved values of the two terms, as in the balanced models of~\citet{Schuldt2026a}, would require a larger rescaling, if the solution did not change.

A parametric model that is flexible enough would fit both sets of constraints simultaneously. 
The tension therefore indicates that the mass model, the data model of the SB, or both are incomplete. 
This can be due to the following reasons. 
\begin{enumerate}
    \item Rigidity of the cluster-scale mass distribution. Three elliptical cored isothermal halos with no higher-order multipoles, together with 253 members on scatter-free scaling relations, may not reproduce the detailed shape of the potential at the position of the Snake ($\approx120$\,kpc from the BCG) and elsewhere at the same time. The coherent shifts of DM2, DM3, and the external shear with respect to the point-like model (cf.~Table~\ref{tab:posteriors}) suggest that the global components are being used to adjust the local potential at the arc.
    \item Mass of member 3933. The extended model requires a velocity dispersion for member 3933 that exceeds its kinematic prior by $\approx5$ prior widths, but is close to the value predicted by the $\sigma_0$--$L$ relation (cf.~Fig.~\ref{fig:scalingrel}). Either the measured velocity dispersion underestimates the dPIE $\sigma_0$ of this galaxy, or member 3933 is compensating for mass that the model lacks near the northern part of the arc, such as an un-modelled galaxy along the line of sight or a faint member.
    \item Double use of the Snake knots. The 21 Snake images enter both $\chipl$ and $\chiext$, so the information from the arc is partly counted twice and its effective weight grows further. \citet{Schuldt2026a} tested this by removing the image positions of the SN host from the position term, and found nearly unchanged $\drms$ ($0.70''$ instead of $0.73''$ in the pixel-dominated case, and $0.44''$ in both balanced models). 
    \item Systematics in the SB model. These include the Gaussian PSF, the source regularisation, and the unmodelled light of the cluster members (Sect.~\ref{sec:systematics}).
\end{enumerate}
Distinguishing among these causes will require the tests we suggest in Sect.~\ref{sec:systematics}. 
What is already clear is that the choice between the two models is not neutral. 
For 17 of the 32 parameters, the difference between the two medians exceeds three times the statistical uncertainty of the extended model. 
This difference is a direct, lower-limit estimate of the systematic uncertainty associated with the choice of constraints and weighting. 

\subsection{Statistical versus systematic uncertainties}
\label{sec:systematics}

The uncertainties reported in Table~\ref{tab:posteriors} are statistical and conditional on the model assumptions. Several of these assumptions affect the extended model directly.\begin{itemize}
    \item Weighting. For parameters constrained mainly by the pixels, the posterior width scales as $w^{-1/2}$ (Sect.~\ref{sec:extended}), so the precision gain depends on a heuristic choice. 
    The adopted rescaling factor, $f=10$, can be split into two parts. 
    A factor of $\big( \chi^{2,\rm orig}_{\rm ext} / N_{\rm pix} \big)^{1/2} \approx 3.6$ would in any case be required to bring the reduced pixel $\chi^2$ computed with the original error map to unity (Sect.~\ref{sec:snake_rec}). 
    The remaining factor of $f/3.6 \approx 2.8$ is the actual weighting choice. 
    \item PSF. The Gaussian PSF (FWHM $0.045''$) lacks the diffraction spikes and extended wings of the NIRCam PSF. For a smooth, low-surface-brightness arc the effect is mostly a redistribution of flux on scales of a few pixels, which the source reconstruction can partly absorb. For the compact knots, however, a mis-estimated PSF core can bias the reconstructed knot sizes and hence the local magnification. \citet{Schuldt2026a} likewise adopted an approximate PSF for their long chains and verified with shorter runs that a PSF built from stars led to the same conclusions. 
    \item Source reconstruction. The results depend on the size and resolution of the source grid and on the form and strength of the regularisation. The posterior of $\lambda$ is narrow, $77^{+9}_{-7}$, but different regularisation schemes (e.g.~gradient versus curvature, or adaptive grids) were not tested. 
    \item Light of the cluster members and intra-cluster light. Within the adopted masks, we did not explicitly model or subtract the light from bright cluster members adjacent to the arc or the intra-cluster light, in contrast to the treatment adopted by~\citet{Eichner2013}, \citet{Acebron2024}, and \citet{Schuldt2026a, Schuldt2026b}. Residual contamination from cluster-member light was also reported by~\citet{Galan2026}. Such contamination may be partially absorbed into the reconstructed source SB or compensated for by adjustments in the lens mass model, potentially introducing systematic biases. 
\end{itemize}
Together with the model-to-model shifts found in Sect.~\ref{sec:accuracy}, these considerations support the conclusion of~\citet{Schuldt2026a}. Once the SB of extended arcs is used, the statistical uncertainties of cluster mass models become smaller than the systematic ones, and the latter must be quantified explicitly. This requires, for example, a set of alternative parametrisations of the mass, several weighting schemes, and different source models.

\subsection{Local versus global constraints}
\label{sec:localglobal}

The gain in precision decreases with the distance of the mass component from the arc. 
The perturbers (at $2$--$8''$) gain most, the halos DM2 and DM1 (at $\approx13$--$21''$) gain a factor of $\approx2$, and the distant halo DM3 gains nothing. 
The SB of a single arc thus mainly improves the model locally. 
Quantities evaluated near the Snake, such as the magnification of its knots, the position of the critical curve along the arc, and the mass of the adjacent members, benefit directly. 
Quantities evaluated elsewhere in the cluster, such as the magnification maps used for high-redshift sources in other regions or the time delays of transients far from the arc, need not become more precise, and they may even shift because of the tension discussed above. 
A global improvement will require SB constraints from several extended arcs at different positions and redshifts (e.g.~\citealt{Urcelay2026}). 
Arcs at different redshifts also help to break the mass-sheet degeneracy~\citep{Falco1985, Schneider2013}, which is particularly relevant for time-delay cosmography with cluster-lensed supernovae~\citep[e.g.][]{Grillo2020}.

\subsection{Computational cost}
\label{sec:cost}

The point-like model with 115 images and 32 free parameters was sampled in $\approx2$ days, and the extended model with $25\,434$ pixels in $\approx10$ days on a $100$-core machine. 
For comparison, \citet{Acebron2024} reported that a single optimisation of their extended model of SDSS\,J1029$+$2623 ($\sim78\,000$ pixels) required $\sim100$ GB of memory for $\sim 5$ days on one core, with Markov chains lasting several months. 
\citet{Schuldt2026a} ran their final chains for 96 days ($\sim77\,000$ pixels). 
The problems differ in the number of pixels, the source grids, the PSF treatment, the number of mass components, the samplers, and the hardware, so this comparison is only indicative. 
It nevertheless shows that fast codes such as \gravity{} make SB modelling of cluster lenses computationally practical, making the multiple runs needed to assess systematic uncertainties feasible.


\section{Summary and conclusions}
\label{sec:conclusions}

We have presented an updated SL analysis of the galaxy cluster MACS\,J1206.2$-$0847, based on the new JWST/NIRCam imaging from the SLICE programme combined with archival HST and MUSE data. 
We built two parametric models with \gravity{}: one constrained by the positions of the multiple images, and one that also fits the pixel-level SB of the Snake arc and its counter-image. 
Our main results are the following.
\begin{enumerate}
\item The new JWST observations increase the number of spectroscopic multiple images from 82 to 115, belonging to 28 background sources at $1.01\le z\le6.06$. The number of images of Snake knots increases from 3 to 21 (seven knots).
\item The point-like model, in which five members adjacent to the Snake are optimised outside the scaling relations, reproduces the image positions with $\drms=0.36''$ ($\chi^2/{\rm d.o.f.}=141/126$), compared with $0.44$--$0.46''$ for previous models based on 82 multiple images. The five perturbers remain weakly constrained: their velocity dispersions and their truncation radii are mostly prior-dominated. 
\item Adding $25\,434$ F150W2 pixels, weighted so that their expected contribution to the $\chi^2$ is comparable to that of the 230 image coordinates, reduces the statistical uncertainty of 29 of the 32 free parameters. The gain is concentrated in the mass profiles near the Snake. The velocity-dispersion uncertainties of the five perturbers shrink by factors of 1.2--8.3 and their truncation radii are measured to 8--18\%. 
\item The extended model reproduces the Snake knots better (with $\drms^{\rm Snake}$ going from $0.20''$ to $0.10''$) and reduces the scatter of the SB residuals by a factor of $3.2$. However, it fits the other multiple images worse ($\drms=0.63''$). Twelve parameters shift by more than $3\sigma$ of the point-like posterior. The velocity dispersion of member 3933 ($221\pm3$\,km\,s$^{-1}$) is in large tension with its kinematic prior ($182.0\pm7.7$\,km\,s$^{-1}$), but close to the value predicted by the $\sigma_0$--$L$ relation, and the offset is comparable to that found between aperture kinematics and dynamical models of cluster members~\citep{Bianchetti2026}. 
\item The SB residuals remain above the noise level (reduced pixel $\chi^2\approx13.3$ with the original non-rescaled error map). 
\item The SB constrains the truncation radii of the five perturbers individually. In the plane of maximum circular velocity versus subhalo mass, four of the perturbers lie between the relations of simulated and observed subhalos of~\citet{Meneghetti2020}, whilst 4604 lies above both. 
\item The point-like and extended models were sampled in $\approx2$ days and $\approx10$ days, respectively, on a 100-core machine, which makes systematic tests of weighting schemes, PSF models, source models, and mass parametrisations computationally feasible.
\end{enumerate}
In this work, we have also used SL to measure the sizes of the early-type cluster members in the core of \mj{}, that is, the truncation radii of their dark-matter halos. 
We relied on the SL signal, combined with the kinematic priors on the velocity dispersions, to study the truncation of elliptical galaxies in the cluster. 
The SB of the Snake constrains the truncation radii of the five members adjacent to it, at $\approx100$--$130$\,kpc from the BCG, individually, and those of the other members collectively, through the normalisation of the $r_{\rm cut}$--$L$ relation. 
Truncation radii measured from the SB of extended arcs thus offer galaxy-by-galaxy tests of the compactness of cluster substructures, provided that their systematic uncertainties are quantified. 

Pixel-level constraints from a single JWST arc thus bring a cluster lens model into a regime in which the statistical uncertainties are smaller than the differences between reasonable modelling choices, and they reveal where standard parametric models, or the SB data model, are insufficient. 
Future work will include the SB of several NIRCam bands of the Snake, more flexible descriptions of the cluster-scale mass and of the members near the arcs, and an explicit budget of systematic uncertainties. 
These steps are required before the gain in precision can be turned into more accurate mass and magnification maps and into competitive constraints for e.g.~time-delay cosmography with cluster lenses.

The MCMC chains and data products generated in this work, including the magnification, convergence, and deflection-angle maps, as well as the best-fitting model-parameter values, will be publicly released upon publication\footnote{\url{https://www.fe.infn.it/astro/lensing/}}.

\begin{acknowledgements}
LB is indebted to the communities behind the multiple free, libre, and open-source software packages on which we all depend. 
LB, WJRE, and CS acknowledge the support by the Italian Ministry of University and Research (grant FIS2023-01611, CUP C53C25000300001). 
  This work used the following software packages:
    \href{https://www.python.org/}{\texttt{Python}}~\citep{python},
    \href{https://github.com/numpy/numpy}{\texttt{NumPy}}~\citep{numpy1, numpy2},
    \href{https://github.com/scipy/scipy}{\texttt{SciPy}}~\citep{scipy}
    \href{https://github.com/astropy/astropy}{\texttt{Astropy}}~\citep{astropy1, astropy2},
    \href{https://github.com/matplotlib/matplotlib}{\texttt{matplotlib}}~\citep{matplotlib},
    \href{}{\textsc{Gravity.jl}}~\citep{Lombardi2024},
    \href{}{\texttt{ShedLight}}~\citep{shedlight},
    \href{https://sites.google.com/cfa.harvard.edu/saoimageds9/home}{\texttt{ds9}}~\citep{ds9},
    \href{https://www.star.bris.ac.uk/~mbt/topcat/}{\texttt{topcat}}~\citep{topcat},
    \href{https://git-scm.com/}{\texttt{git}},
    \href{https://www.gnu.org/software/bash/}{\texttt{bash}}~\citep{gnu2007free}.
\end{acknowledgements}


%

\bibliographystyle{aa}
\bibliography{references}

\begin{appendix}





\onecolumn
\section{Multiple-image catalogue}
\label{app:catalogue}

Table~\ref{tab:catalogue} lists the 115 multiple images used in this work, expressed in the International Celestial Reference System (ICRS) frame. Positions of new images and of the images re-measured in JWST data refer to the F150W2 image.

\begingroup\small\setlength{\tabcolsep}{7pt}
\begin{longtable}{lccccccccl}
\caption{\label{tab:catalogue}Point-like multiple images used as constraints.}\\
\hline\hline\noalign{\smallskip}
ID & Source \# & RA & Dec & $z$ & $\sigma_x$ & $\sigma_y$ & $\theta_{\sigma}$ & New & Detection \\
 & & (deg) & (deg) & & (arcsec) & (arcsec) & (rad) & & \\
\noalign{\smallskip}\hline\noalign{\smallskip}
\endfirsthead
\caption{continued.}\\
\hline\hline\noalign{\smallskip}
ID & Source \# & RA & Dec & $z$ & $\sigma_x$ & $\sigma_y$ & $\theta_{\sigma}$ & New & Detection \\
 & & (deg) & (deg) & & (arcsec) & (arcsec) & (rad) & & \\
\noalign{\smallskip}\hline\noalign{\smallskip}
\endhead
\noalign{\smallskip}\hline
\endfoot
\noalign{\smallskip}\hline\noalign{\smallskip}
\multicolumn{10}{p{\dimexpr\textwidth-2\tabcolsep\relax}}{\footnotesize \textbf{Notes.} This table provides the coordinates of the 115 multiple images used in this work,  in the International Celestial Reference System (ICRS) frame. The positional uncertainty of each image is an error ellipse with semi-axes $\sigma_x$ and $\sigma_y$ and orientation $\theta_{\sigma}$, the latter measured counter-clockwise from the positive $y$-axis (East of North). For circular uncertainties ($\sigma_x=\sigma_y$), $\theta_{\sigma}$ is irrelevant and set to 0. The column ``New'' flags the multiple images identified in this work (1) and those already included in B19 (0). The ``Source \#'' column gives the index of the (knot-level) family used in the likelihood (36 in total, belonging to 28 distinct background galaxies).}\\
\endlastfoot
1a & 1 & 181.5509049 & $-8.7974298$ & 1.0121 & 0.3 & 0.3 & $0$ & 0 & HST/F606W \\
1b & 1 & 181.5495827 & $-8.7993045$ & 1.0121 & 0.3 & 0.3 & $0$ & 0 & HST/F606W \\
1c & 1 & 181.5488565 & $-8.8066662$ & 1.0121 & 0.3 & 0.3 & $0$ & 0 & HST/F606W \\
2.1a & 2 & 181.5467777 & $-8.7956823$ & 1.0369 & 0.3 & 0.3 & $0$ & 0 & HST/F105W \\
2.1b & 2 & 181.5448063 & $-8.7995546$ & 1.0369 & 0.3 & 0.3 & $0$ & 0 & HST/F105W \\
2.1c & 2 & 181.5450890 & $-8.8030538$ & 1.0369 & 0.3 & 0.3 & $0$ & 0 & HST/F105W \\
2.2a & 28 & 181.5469474 & $-8.7954492$ & 1.0369 & 0.3 & 0.3 & $0$ & 1 & JWST/F150W2 \\
2.2b & 28 & 181.5447302 & $-8.8001475$ & 1.0369 & 0.3 & 0.3 & $0$ & 1 & JWST/F150W2 \\
2.2c & 28 & 181.5450666 & $-8.8027174$ & 1.0369 & 0.3 & 0.3 & $0$ & 1 & JWST/F150W2 \\
2.3a & 32 & 181.5447069 & $-8.8006174$ & 1.0369 & 0.3 & 0.3 & $0$ & 1 & JWST/F150W2 \\
2.3b & 32 & 181.5447406 & $-8.8010280$ & 1.0369 & 0.3 & 0.3 & $0$ & 1 & JWST/F150W2 \\
2.3c & 32 & 181.5447787 & $-8.8019736$ & 1.0369 & 0.3 & 0.3 & $0$ & 1 & JWST/F150W2 \\
2.3d & 32 & 181.5448626 & $-8.8021801$ & 1.0369 & 0.3 & 0.3 & $0$ & 1 & JWST/F150W2 \\
2.4a & 33 & 181.5447152 & $-8.8005279$ & 1.0369 & 0.3 & 0.3 & $0$ & 1 & JWST/F150W2 \\
2.4b & 33 & 181.5447472 & $-8.8011274$ & 1.0369 & 0.3 & 0.3 & $0$ & 1 & JWST/F150W2 \\
2.4c & 33 & 181.5447520 & $-8.8018604$ & 1.0369 & 0.3 & 0.3 & $0$ & 1 & JWST/F150W2 \\
2.4d & 33 & 181.5449179 & $-8.8022893$ & 1.0369 & 0.3 & 0.3 & $0$ & 1 & JWST/F150W2 \\
2.5a & 34 & 181.5447733 & $-8.8006380$ & 1.0369 & 0.3 & 0.3 & $0$ & 1 & JWST/F150W2 \\
2.5b & 34 & 181.5448277 & $-8.8010536$ & 1.0369 & 0.3 & 0.3 & $0$ & 1 & JWST/F150W2 \\
2.6a & 35 & 181.5449014 & $-8.8020466$ & 1.0369 & 0.1 & 0.3 & $-1.02$ & 1 & JWST/F150W2 \\
2.6b & 35 & 181.5449875 & $-8.8021914$ & 1.0369 & 0.1 & 0.3 & $-1.10$ & 1 & JWST/F150W2 \\
2.8a & 36 & 181.5469210 & $-8.7954973$ & 1.0369 & 0.3 & 0.3 & $0$ & 1 & JWST/F150W2 \\
2.8b & 36 & 181.5447511 & $-8.7999188$ & 1.0369 & 0.3 & 0.3 & $0$ & 1 & JWST/F150W2 \\
2.8c & 36 & 181.5450882 & $-8.8028377$ & 1.0369 & 0.3 & 0.3 & $0$ & 1 & JWST/F150W2 \\
3a & 3 & 181.5505496 & $-8.7955763$ & 1.0433 & 0.3 & 0.3 & $0$ & 0 & HST/F606W \\
3b & 3 & 181.5475989 & $-8.7998125$ & 1.0433 & 0.3 & 0.3 & $0$ & 0 & HST/F606W \\
3c & 3 & 181.5485817 & $-8.8052881$ & 1.0433 & 0.3 & 0.3 & $0$ & 0 & HST/F606W \\
4a & 4 & 181.5528972 & $-8.7947331$ & 1.4248 & 0.5 & 0.5 & $0$ & 0 & MUSE \\
4b & 4 & 181.5489871 & $-8.8001430$ & 1.4248 & 2.0 & 0.3 & $1.16$ & 0 & MUSE \\
4c & 4 & 181.5497396 & $-8.8079718$ & 1.4248 & 0.5 & 0.5 & $0$ & 0 & MUSE \\
5a & 5 & 181.5535447 & $-8.7951942$ & 1.4254 & 0.3 & 0.3 & $0$ & 0 & HST/F110W \\
5b & 5 & 181.5542241 & $-8.8015537$ & 1.4254 & 0.3 & 0.3 & $0$ & 0 & HST/F110W \\
5c & 5 & 181.5499929 & $-8.8080998$ & 1.4254 & 0.3 & 0.3 & $0$ & 0 & HST/F110W \\
6a & 6 & 181.5499720 & $-8.7963691$ & 1.4255 & 0.3 & 0.3 & $0$ & 0 & HST/F606W \\
6b & 6 & 181.5481181 & $-8.7970676$ & 1.4255 & 0.3 & 0.3 & $0$ & 0 & HST/F606W \\
6c & 6 & 181.5480367 & $-8.8092923$ & 1.4255 & 0.3 & 0.3 & $0$ & 0 & HST/F606W \\
7a & 7 & 181.5505457 & $-8.7957125$ & 1.4257 & 0.3 & 0.3 & $0$ & 0 & HST/F606W \\
7b & 7 & 181.5471807 & $-8.7980003$ & 1.4257 & 0.3 & 0.3 & $0$ & 0 & HST/F606W \\
7c & 7 & 181.5513234 & $-8.8003355$ & 1.4257 & 0.3 & 0.3 & $0$ & 0 & HST/F606W \\
7d & 7 & 181.5521936 & $-8.8004055$ & 1.4257 & 0.3 & 0.3 & $0$ & 0 & HST/F606W \\
7e & 7 & 181.5482895 & $-8.8088613$ & 1.4257 & 0.3 & 0.3 & $0$ & 0 & HST/F606W \\
8a & 8 & 181.5536442 & $-8.7957579$ & 1.4864 & 0.3 & 0.3 & $0$ & 0 & HST/F110W \\
8b & 8 & 181.5545114 & $-8.8011057$ & 1.4864 & 0.3 & 0.3 & $0$ & 0 & HST/F110W \\
8c & 8 & 181.5499445 & $-8.8088886$ & 1.4864 & 0.3 & 0.3 & $0$ & 0 & HST/F110W \\
9a & 9 & 181.5467108 & $-8.7931546$ & 1.9600 & 0.3 & 0.3 & $0$ & 0 & HST/F606W \\
9b & 9 & 181.5432550 & $-8.7978109$ & 1.9600 & 0.3 & 0.3 & $0$ & 0 & HST/F606W \\
9c & 9 & 181.5443490 & $-8.8074936$ & 1.9600 & 0.3 & 0.3 & $0$ & 0 & HST/F606W \\
10a & 10 & 181.5524375 & $-8.7950025$ & 2.5393 & 0.3 & 0.3 & $0$ & 0 & HST/F606W \\
10b & 10 & 181.5465916 & $-8.7974673$ & 2.5393 & 0.3 & 0.3 & $0$ & 0 & HST/F606W \\
10c & 10 & 181.5504741 & $-8.7999590$ & 2.5393 & 0.3 & 0.3 & $0$ & 0 & HST/F606W \\
10d & 10 & 181.5548819 & $-8.8001622$ & 2.5393 & 0.3 & 0.3 & $0$ & 0 & HST/F606W \\
10e & 10 & 181.5488141 & $-8.8118150$ & 2.5393 & 0.3 & 0.3 & $0$ & 0 & HST/F606W \\
11a & 11 & 181.5626344 & $-8.7966922$ & 3.0358 & 0.3 & 0.3 & $0$ & 0 & HST/F606W \\
11b & 11 & 181.5624820 & $-8.8049133$ & 3.0358 & 0.3 & 0.3 & $0$ & 0 & HST/F606W \\
11c & 11 & 181.5605566 & $-8.8089997$ & 3.0358 & 0.3 & 0.3 & $0$ & 0 & HST/F606W \\
12a & 12 & 181.5486193 & $-8.7937189$ & 3.3890 & 0.5 & 0.5 & $0$ & 0 & MUSE \\
12b & 12 & 181.5461086 & $-8.7953888$ & 3.3890 & 0.5 & 0.5 & $0$ & 0 & MUSE \\
12c & 12 & 181.5532559 & $-8.8001987$ & 3.3890 & 0.5 & 0.5 & $0$ & 0 & MUSE \\
13a & 13 & 181.5494372 & $-8.8017571$ & 3.3961 & 0.3 & 0.3 & $0$ & 0 & MUSE+JWST/F150W2 \\
13b & 13 & 181.5477801 & $-8.8021295$ & 3.3961 & 0.3 & 0.3 & $0$ & 0 & MUSE+JWST/F150W2 \\
13c & 13 & 181.5537797 & $-8.8047143$ & 3.3961 & 0.3 & 0.3 & $0$ & 0 & MUSE+JWST/F150W2 \\
13d & 13 & 181.5513427 & $-8.8069173$ & 3.3961 & 0.3 & 0.3 & $0$ & 0 & MUSE+JWST/F150W2 \\
14.1a & 14 & 181.5665411 & $-8.8044844$ & 3.7531 & 0.3 & 0.3 & $0$ & 0 & HST/F625W \\
14.1b & 14 & 181.5664573 & $-8.8047374$ & 3.7531 & 0.3 & 0.3 & $0$ & 0 & HST/F625W \\
14.1c & 14 & 181.5664582 & $-8.8051516$ & 3.7531 & 0.3 & 0.3 & $0$ & 0 & HST/F625W \\
14.1d & 14 & 181.5662620 & $-8.8063317$ & 3.7531 & 0.3 & 0.3 & $0$ & 0 & HST/F625W \\
14.1e & 14 & 181.5655803 & $-8.8076956$ & 3.7531 & 0.3 & 0.3 & $0$ & 0 & HST/F625W \\
14.2a & 29 & 181.5665906 & $-8.8044049$ & 3.7531 & 0.3 & 0.3 & $0$ & 1 & JWST/F150W2 \\
14.2b & 29 & 181.5664699 & $-8.8047949$ & 3.7531 & 0.3 & 0.3 & $0$ & 1 & JWST/F150W2 \\
14.2c & 29 & 181.5664859 & $-8.8050896$ & 3.7531 & 0.3 & 0.3 & $0$ & 1 & JWST/F150W2 \\
14.2d & 29 & 181.5662388 & $-8.8064485$ & 3.7531 & 0.3 & 0.3 & $0$ & 1 & JWST/F150W2 \\
14.2e & 29 & 181.5656675 & $-8.8075702$ & 3.7531 & 0.3 & 0.3 & $0$ & 1 & JWST/F150W2 \\
15a & 15 & 181.5559692 & $-8.7916691$ & 3.7611 & 0.3 & 0.3 & $0$ & 0 & HST/F606W \\
15b & 15 & 181.5575904 & $-8.8030603$ & 3.7611 & 0.3 & 0.3 & $0$ & 0 & HST/F606W \\
15c & 15 & 181.5517358 & $-8.8109777$ & 3.7611 & 0.3 & 0.3 & $0$ & 0 & HST/F606W \\
16a & 16 & 181.5545713 & $-8.7912040$ & 3.7617 & 0.5 & 0.5 & $0$ & 0 & MUSE \\
16b & 16 & 181.5464525 & $-8.7996728$ & 3.7617 & 0.5 & 0.5 & $0$ & 0 & MUSE \\
16c & 16 & 181.5565072 & $-8.8024729$ & 3.7617 & 0.5 & 0.5 & $0$ & 0 & MUSE \\
17a & 17 & 181.5561287 & $-8.7955891$ & 3.8224 & 0.3 & 0.3 & $0$ & 0 & MUSE+JWST/F150W2 \\
17b & 17 & 181.5569431 & $-8.7994535$ & 3.8224 & 0.3 & 0.3 & $0$ & 0 & MUSE+JWST/F150W2 \\
18a & 18 & 181.5553639 & $-8.7967197$ & 4.0400 & 0.3 & 0.3 & $0$ & 0 & HST/F814W \\
18b & 18 & 181.5559117 & $-8.7986051$ & 4.0400 & 0.3 & 0.3 & $0$ & 0 & HST/F814W \\
19a & 19 & 181.5620697 & $-8.7948907$ & 4.0520 & 0.3 & 0.3 & $0$ & 0 & HST/F814W \\
19b & 19 & 181.5618681 & $-8.8052502$ & 4.0520 & 0.3 & 0.3 & $0$ & 0 & HST/F814W \\
19c & 19 & 181.5597769 & $-8.8094751$ & 4.0520 & 0.3 & 0.3 & $0$ & 0 & HST/F814W \\
20a & 20 & 181.5474599 & $-8.8004776$ & 4.0553 & 0.5 & 0.5 & $0$ & 0 & MUSE \\
20b & 20 & 181.5568265 & $-8.8038154$ & 4.0553 & 0.5 & 0.5 & $0$ & 0 & MUSE \\
21a & 21 & 181.5434080 & $-8.7977035$ & 4.0718 & 0.3 & 0.3 & $0$ & 0 & MUSE+JWST/F150W2 \\
21b & 21 & 181.5514491 & $-8.8008162$ & 4.0718 & 0.5 & 0.5 & $0$ & 0 & MUSE \\
21c & 21 & 181.5528376 & $-8.8011164$ & 4.0718 & 0.5 & 0.5 & $0$ & 0 & MUSE \\
21d & 21 & 181.5533886 & $-8.8012174$ & 4.0718 & 0.3 & 0.3 & $0$ & 0 & MUSE+JWST/F150W2 \\
22a & 22 & 181.5443126 & $-8.7914239$ & 4.2913 & 0.3 & 0.3 & $0$ & 0 & HST/F105W \\
22c & 22 & 181.5408693 & $-8.8060994$ & 4.2913 & 0.3 & 0.3 & $0$ & 0 & HST/F105W \\
23a & 23 & 181.5632399 & $-8.7968946$ & 4.7293 & 0.5 & 0.5 & $0$ & 0 & MUSE \\
23b & 23 & 181.5635243 & $-8.8036720$ & 4.7293 & 0.5 & 0.5 & $0$ & 0 & MUSE \\
24a & 24 & 181.5513666 & $-8.7912971$ & 5.6984 & 0.3 & 0.3 & $0$ & 0 & HST/F105W \\
24b & 24 & 181.5440620 & $-8.7971030$ & 5.6984 & 0.3 & 0.3 & $0$ & 0 & HST/F105W \\
24c & 24 & 181.5509080 & $-8.8006086$ & 5.6984 & 0.3 & 0.3 & $0$ & 0 & MUSE+JWST/F150W2 \\
24d & 24 & 181.5551963 & $-8.8010781$ & 5.6984 & 0.3 & 0.3 & $0$ & 0 & HST/F105W \\
25a & 25 & 181.5597019 & $-8.7965636$ & 5.7927 & 0.5 & 0.5 & $0$ & 0 & MUSE \\
25b & 25 & 181.5600892 & $-8.8001787$ & 5.7927 & 0.5 & 0.5 & $0$ & 0 & MUSE \\
26a & 26 & 181.5506984 & $-8.8031137$ & 6.0106 & 0.5 & 0.5 & $0$ & 0 & MUSE \\
26b & 26 & 181.5511989 & $-8.8036702$ & 6.0106 & 0.5 & 0.5 & $0$ & 0 & MUSE \\
27a & 27 & 181.5532386 & $-8.7988273$ & 6.0601 & 0.5 & 0.5 & $0$ & 0 & MUSE \\
27b & 27 & 181.5516782 & $-8.7991691$ & 6.0601 & 0.5 & 0.5 & $0$ & 0 & MUSE \\
28.1a & 30 & 181.5523743 & $-8.7952267$ & 2.5371 & 0.3 & 0.3 & $0$ & 1 & JWST/F150W2 \\
28.1b & 30 & 181.5467579 & $-8.7973150$ & 2.5371 & 0.3 & 0.3 & $0$ & 1 & JWST/F150W2 \\
28.1c & 30 & 181.5504801 & $-8.7998585$ & 2.5371 & 0.3 & 0.3 & $0$ & 1 & JWST/F150W2 \\
28.1d & 30 & 181.5548055 & $-8.8000161$ & 2.5371 & 0.3 & 0.3 & $0$ & 1 & JWST/F150W2 \\
28.1e & 30 & 181.5487702 & $-8.8119424$ & 2.5371 & 0.3 & 0.3 & $0$ & 1 & JWST/F150W2 \\
28.2a & 31 & 181.5524194 & $-8.7954499$ & 2.5371 & 0.3 & 0.3 & $0$ & 1 & JWST/F150W2 \\
28.2b & 31 & 181.5469165 & $-8.7972065$ & 2.5371 & 0.3 & 0.3 & $0$ & 1 & JWST/F150W2 \\
28.2c & 31 & 181.5504330 & $-8.7997305$ & 2.5371 & 0.3 & 0.3 & $0$ & 1 & JWST/F150W2 \\
28.2d & 31 & 181.5547114 & $-8.7998464$ & 2.5371 & 0.3 & 0.3 & $0$ & 1 & JWST/F150W2 \\
28.2e & 31 & 181.5487290 & $-8.8120297$ & 2.5371 & 0.3 & 0.3 & $0$ & 1 & JWST/F150W2 \\
\end{longtable}
\endgroup
\twocolumn

\onecolumn
\section{Posterior distributions}
\label{app:corner}

\begin{figure}[h!]
    \centering
    \figph{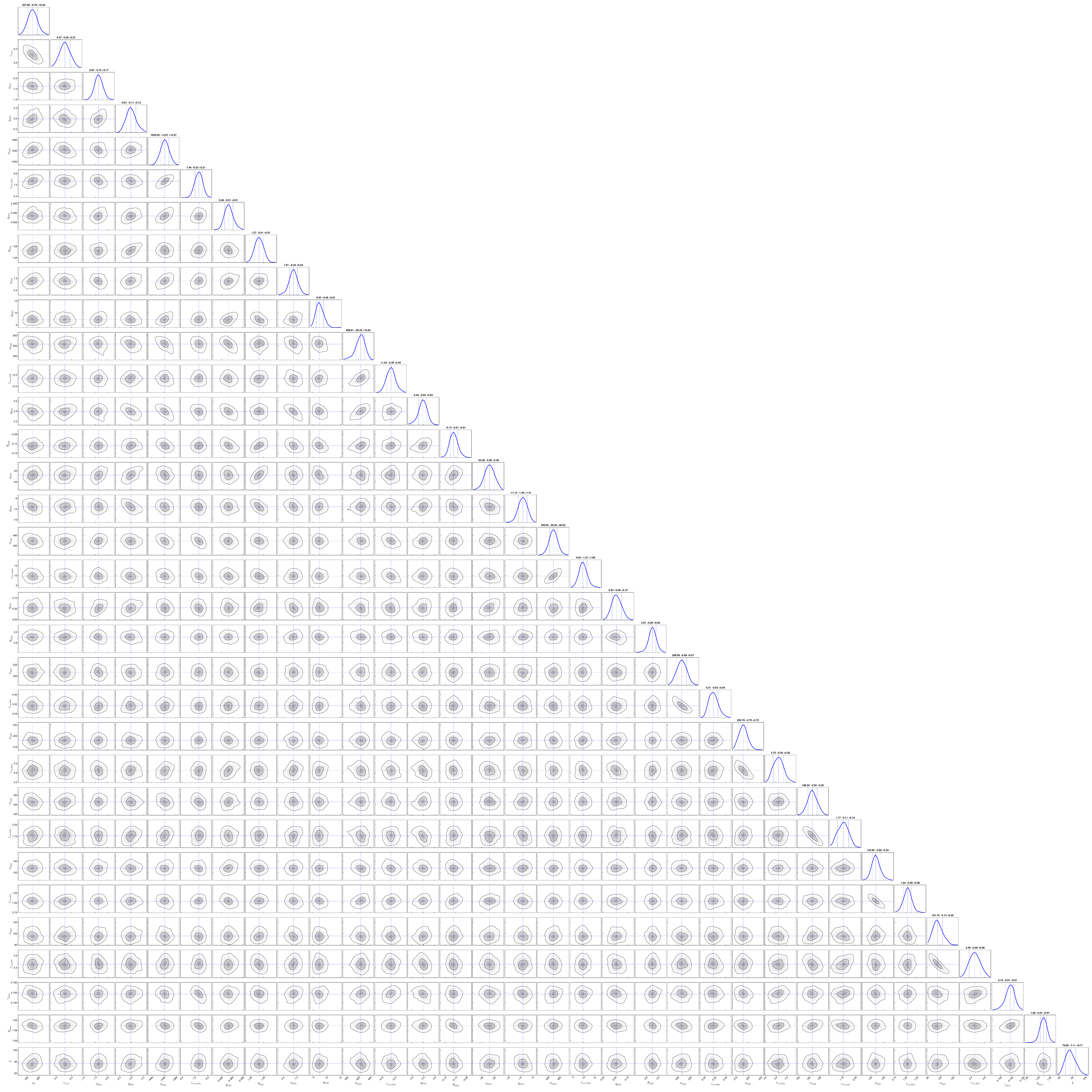}{\textwidth}{14cm}
    \caption{Marginalised posteriors of all $33$ free parameters for the extended model.}
    \label{fig:cornerfull}
\end{figure}

\onecolumn
\section{Full catalogue of velocity dispersions}
\label{app:granata26}

In this appendix, we present the kinematic catalogue for MJ1206; the procedure adopted for the kinematic measurements is described in~\citet{Granata2026}. 
The eight galaxies marked with an asterisk were excluded from the Faber--Jackson relation fit, as their spectra did not exhibit the typical features of passive/early-type galaxies.
The four Snake perturbers with measured velocity dispersion are: ID$4604 \to 30060$, ID$3933 \to 30467$, ID$4169 \to 30511$ and ID$4084 \to 29651$. 

\begin{longtable}{llllrrr}
\caption{Velocity-dispersion catalogue for MJ1206.}\label{tab:velocity-dispersion-1206} \\
\toprule
\toprule
ID & RA    & Dec   & $z$ & $\sigma$ & $\mathrm{er}_{\sigma}$ & S/N \\
   & (deg) & (deg) &     & (km/s)   & (km/s)                 &     \\
\midrule
\endfirsthead
\multicolumn{7}{c}{\tablename~\thetable{} (continued)} \\
\toprule
\toprule
ID & RA    & Dec   & $z$ & $\sigma$ & $\mathrm{er}_{\sigma}$ & S/N \\
   & (deg) & (deg) &     & (km/s)   & (km/s)                 &     \\
\midrule
\endhead
\midrule
\multicolumn{7}{r}{Continued on next page} \\
\endfoot
\bottomrule
\endlastfoot
28252$^{*}$ & 181.560465 & $-$8.812893 & 0.4459 & 56.6 & 10.9 & 11.9 \\
28442$^{*}$ & 181.547707 & $-$8.810972 & 0.4257 & 37.1 & 10.7 & 13.3 \\
28893 & 181.541335 & $-$8.807615 & 0.4413 & 143.4 & 4.9 & 24.5 \\
28899 & 181.558886 & $-$8.807559 & 0.4406 & 112.5 & 4.7 & 21.0 \\
29122 & 181.555259 & $-$8.806101 & 0.4395 & 107.3 & 4.7 & 17.8 \\
29252 & 181.557092 & $-$8.806018 & 0.4422 & 225.1 & 2.1 & 75.8 \\
29280$^{*}$ & 181.547327 & $-$8.806142 & 0.427 & 95.4 & 2.0 & 55.5 \\
29282 & 181.548076 & $-$8.80538 & 0.4284 & 135.6 & 2.8 & 38.2 \\
29340 & 181.551215 & $-$8.804516 & 0.4332 & 129.4 & 3.5 & 31.8 \\
29359 & 181.566661 & $-$8.804784 & 0.4358 & 81.1 & 3.7 & 19.8 \\
29429 & 181.535835 & $-$8.803451 & 0.4448 & 143.8 & 5.8 & 22.8 \\
29435 & 181.537702 & $-$8.803579 & 0.4372 & 166.0 & 4.4 & 30.2 \\
29458 & 181.565542 & $-$8.803399 & 0.4383 & 159.0 & 4.9 & 28.5 \\
29470 & 181.558773 & $-$8.802691 & 0.4418 & 108.5 & 6.0 & 17.8 \\
29503 & 181.553254 & $-$8.80382 & 0.4407 & 151.4 & 4.9 & 28.9 \\
29509 & 181.557573 & $-$8.803745 & 0.4528 & 124.9 & 2.7 & 40.3 \\
29564 & 181.547738 & $-$8.802707 & 0.4441 & 54.2 & 8.3 & 10.5 \\
29623$^{*}$ & 181.541035 & $-$8.802327 & 0.4331 & 70.0 & 3.7 & 27.9 \\
29639 & 181.556128 & $-$8.804542 & 0.4421 & 197.2 & 1.8 & 80.1 \\
29651 & 181.544783 & $-$8.802598 & 0.4448 & 147.3 & 5.9 & 41.0 \\
29677 & 181.565257 & $-$8.806081 & 0.4399 & 254.6 & 2.2 & 79.1 \\
29716 & 181.557393 & $-$8.802336 & 0.4427 & 127.9 & 4.0 & 28.8 \\
29768 & 181.560792 & $-$8.800872 & 0.4398 & 178.3 & 3.0 & 42.2 \\
29827 & 181.55433 & $-$8.802486 & 0.4406 & 128.8 & 3.4 & 30.4 \\
29835 & 181.567071 & $-$8.801744 & 0.4406 & 281.2 & 2.9 & 70.9 \\
29847 & 181.56784 & $-$8.800822 & 0.4393 & 187.0 & 3.2 & 45.2 \\
29883 & 181.555143 & $-$8.80081 & 0.4357 & 184.8 & 4.8 & 28.5 \\
29974$^{*}$ & 181.557956 & $-$8.798956 & 0.4344 & 35.2 & 6.5 & 26.0 \\
29990 & 181.551403 & $-$8.799734 & 0.426 & 144.7 & 2.3 & 52.9 \\
30030 & 181.542377 & $-$8.799101 & 0.4507 & 93.3 & 3.1 & 28.2 \\
30060 & 181.544576 & $-$8.799269 & 0.4438 & 184.9 & 2.9 & 54.2 \\
30074 & 181.558875 & $-$8.798212 & 0.4406 & 189.1 & 3.6 & 40.9 \\
30079 & 181.551178 & $-$8.798844 & 0.439 & 174.0 & 2.9 & 50.0 \\
30080 & 181.54326 & $-$8.798725 & 0.4388 & 145.0 & 2.8 & 39.4 \\
30086 & 181.558297 & $-$8.798362 & 0.4279 & 139.3 & 3.4 & 35.2 \\
30108 & 181.535943 & $-$8.798537 & 0.4299 & 184.2 & 3.0 & 45.4 \\
30157 & 181.562696 & $-$8.798826 & 0.4459 & 223.7 & 3.0 & 53.5 \\
30221 & 181.544936 & $-$8.798138 & 0.4476 & 164.1 & 3.0 & 44.9 \\
30239 & 181.548013 & $-$8.798605 & 0.4454 & 138.7 & 2.0 & 58.1 \\
30372 & 181.548909 & $-$8.796894 & 0.4484 & 115.9 & 5.5 & 30.0 \\
30406 & 181.557361 & $-$8.796159 & 0.4357 & 149.3 & 2.3 & 48.9 \\
30413 & 181.534052 & $-$8.796884 & 0.4393 & 126.1 & 3.3 & 31.6 \\
30452 & 181.568776 & $-$8.795813 & 0.4334 & 129.4 & 5.3 & 20.6 \\
30467 & 181.545625 & $-$8.799686 & 0.4506 & 182.0 & 1.9 & 68.3 \\
30482$^{*}$ & 181.563979 & $-$8.795352 & 0.449 & 49.9 & 8.0 & 22.4 \\
30511 & 181.545168 & $-$8.801791 & 0.4372 & 194.0 & 2.5 & 62.3 \\
30612 & 181.552373 & $-$8.794385 & 0.4475 & 67.9 & 8.0 & 10.5 \\
30628 & 181.549753 & $-$8.793907 & 0.4462 & 93.8 & 4.4 & 19.6 \\
30718 & 181.553098 & $-$8.794855 & 0.4498 & 140.3 & 3.7 & 36.5 \\
30860 & 181.536463 & $-$8.792662 & 0.4351 & 79.1 & 4.9 & 17.3 \\
30870 & 181.552155 & $-$8.793535 & 0.4509 & 230.1 & 4.0 & 42.6 \\
30888 & 181.55062 & $-$8.800939 & 0.4398 & 321.0 & 2.4 & 121.9 \\
31324 & 181.555357 & $-$8.793527 & 0.4281 & 203.1 & 2.1 & 78.3 \\
31499 & 181.539516 & $-$8.791749 & 0.4503 & 231.7 & 2.2 & 80.8 \\
28855 & 181.568526 & $-$8.808086 & 0.4319 & 114.9 & 6.7 & 15.7 \\
31330 & 181.543662 & $-$8.790532 & 0.4336 & 62.0 & 2.4 & 26.2 \\
30626 & 181.537585 & $-$8.793658 & 0.4345 & 76.4 & 7.7 & 11.4 \\
30072$^{*}$ & 181.568355 & $-$8.798285 & 0.4364 & 86.8 & 14.8 & 16.4 \\
29453$^{*}$ & 181.56881 & $-$8.803148 & 0.4365 & 51.4 & 12.1 & 12.7 \\
29091 & 181.570991 & $-$8.806909 & 0.4428 & 101.0 & 3.9 & 24.8 \\
30106 & 181.566006 & $-$8.797562 & 0.444 & 55.8 & 5.9 & 11.3 \\
29376 & 181.571742 & $-$8.806427 & 0.4446 & 224.6 & 2.3 & 71.7 \\
28984 & 181.568562 & $-$8.807159 & 0.4463 & 118.8 & 5.4 & 20.8 \\
30227 & 181.569892 & $-$8.797327 & 0.4469 & 68.8 & 7.3 & 12.5 \\
$-$260 & 181.552532 & $-$8.802266 & 0.4396 & 105.7 & 14.5 & 10.5 \\
\end{longtable}

%

\twocolumn
\end{appendix}
\end{document}